\documentclass[11pt]{article}

\usepackage[utf8]{inputenc}
\usepackage[T1]{fontenc}
\usepackage{amsmath,amssymb}
\usepackage{newtxtext,newtxmath}
\usepackage{graphicx}
\usepackage[margin=1in]{geometry}
\usepackage{xcolor}
\usepackage{hyperref}
\usepackage{xurl}
\usepackage{caption}
\usepackage{booktabs}
\usepackage{float}
\usepackage{setspace}
\usepackage{array}
\usepackage{longtable}
\usepackage{seqsplit}
\usepackage[numbers,super,sort&compress]{natbib}
\usepackage{noindentafter}
\NoIndentAfterEnv{abstract}
\hypersetup{colorlinks=true, linkcolor=blue!60!black, urlcolor=blue!60!black, citecolor=blue!60!black}
\expandafter\def\csname doiurl@10.32470/ccn.2023.1574-0\endcsname{https://2023.ccneuro.org/proceedings/0000487.pdf}
\newcommand{\doitarget}[1]{\ifcsname doiurl@#1\endcsname\csname doiurl@#1\endcsname\else https://doi.org/#1\fi}
\newcommand{\doi}[1]{doi: \href{\doitarget{#1}}{\begingroup\urlstyle{rm}\nolinkurl{#1}\endgroup}}

\newcommand{\methodpara}[1]{\par\noindent\textbf{#1.}~}
\newcommand{\mainfigure}[1]{\includegraphics[width=\linewidth]{#1}}

\title{Discrimination-guided experiments reveal hidden differences among competing models of human visual cortex}

\author{%
    Johannes Roth$^{1,5,*}$,
    Josefine Zerbe$^{1,5}$,
    Heiko H. Sch\"utt$^{2}$,
    Colin Conwell$^{3}$,\\
    Nikolaus Kriegeskorte$^{4}$,
    Martin N. Hebart$^{1,5,\dagger,*}$,
    Tal Golan$^{6,\dagger,*}$
    \\[1em]
    \small
    \begin{tabular}[t]{@{}c@{}}
    $^1$Max Planck Institute for Human Cognitive and Brain Sciences, Leipzig, Germany.\\
    $^2$Dept.\ of Behavioural and Cognitive Sciences, University of Luxembourg, Esch-sur-Alzette, Luxembourg.\\
    $^3$Massachusetts Institute of Technology, Cambridge, MA, USA.\\
    $^4$Zuckerman Mind Brain Behavior Institute, Columbia University, New York, NY, USA.\\
    $^5$Dept.\ of Medicine, Justus Liebig University Giessen, Giessen, Germany.\\
    $^6$Dept.\ of Industrial Engineering and Management; The School of Neuroscience and Cognition;\\
    Data Science Research Center, 
    Ben-Gurion University of the Negev, Beer-Sheva, Israel.\\[0.5em]
    $^\dagger$Shared senior authorship\\
    *Corresponding author
    \end{tabular}
}
\date{December 30, 2026}

\begin{document}

\maketitle

\begin{abstract}

\noindent Deep neural networks have emerged as powerful models of human cortical representation, and comparing their predictions with brain responses promises to reveal the computational principles underlying neural processing. However, even vastly different networks have been shown to predict brain responses similarly well, sometimes approaching the noise ceiling of predictive performance\citep{storrs2021diverse, conwell2024well, hosseini2024universality}. Here we show that discrimination-guided experiments can overcome this apparent convergence, revealing both substantial differences among models and shared limitations in predicting brain responses. We developed a computational framework that searches millions of natural photographs for image sets on which competing models make distinct predictions about representations in human visual cortex. In simulations, these ``controversial'' image sets substantially improved model identification under realistic levels of noise. To test these predictions in vivo, we measured brain responses to these images using ultrahigh-field functional MRI. Models performing similarly on conventional images differed markedly in their alignment with visual cortex on controversial images. At the same time, overall model--brain alignment decreased substantially, leaving considerable reliable structure in cortical responses unexplained. These findings establish discrimination-guided experiments as a principled path beyond the apparent saturation of model--brain comparisons, enabling targeted brain measurements to guide the development of better computational theories of brain function.

\end{abstract}

Rapid advances in artificial intelligence have yielded quantitative models that accurately predict neural responses to a wide range of stimuli. In cognitive computational neuroscience \citep{kriegeskorte2018cognitive}, researchers routinely compare the predictive performance of these models with the aim of identifying the principles underlying brain computation \citep{yamins2016goal, wang2022clipBrain, conwell2024well}. By determining the factors that make models more brain-like, this neuroconnectionist approach promises both a mechanistic understanding of brain function \citep{doerig2023neuroconnectionist} and the development of artificial systems that are more closely aligned with human perception and cognition \citep{sucholutsky2025aligned,muttenthaler2025aligning}.

Despite the general appeal of this comparative approach, models that differ substantially in architecture, learning objective, and training data have been shown to predict brain responses in visual cortex with similar accuracy \citep{storrs2021diverse,conwell2024well}. These and related findings have called into question whether model comparisons based on brain-activity measurements sufficiently constrain accounts of brain computation. Moreover, a growing number of evaluations have yielded predictive accuracy that approaches the performance ceiling imposed by noise and inter-subject variability \citep{storrs2021diverse,konkle2022selfsupervised}, suggesting that conventional models may be reaching saturation in their neural prediction performance. These findings challenge the idea that predictive success of models can drive discovery of computational mechanisms of the brain. 

Researchers have responded to these challenges by proposing stricter criteria for model--brain correspondence \citep{feather2025neuroai,sexton2022reassessing,khosla2026privileged}, but the appropriate constraints remain debated \citep{thobani2025transforms}. Recent theoretical work has further suggested that the choice of comparison metric may matter less than expected \citep{yamins2026contravariance}. Others have interpreted convergence across sufficiently capable models as evidence for universal representations that capture the statistical structure of the world \citep{huh2024platonic,chen2025universal}, yet this view remains contested \citep{bosch2026umwelt,groger2026aristotelian}. What these interpretations have in common is the assumption that conventional stimulus sets obtained through random sampling or manual curation are sufficient for evaluating model--brain alignment.

\begin{figure}
    \centering
    \mainfigure{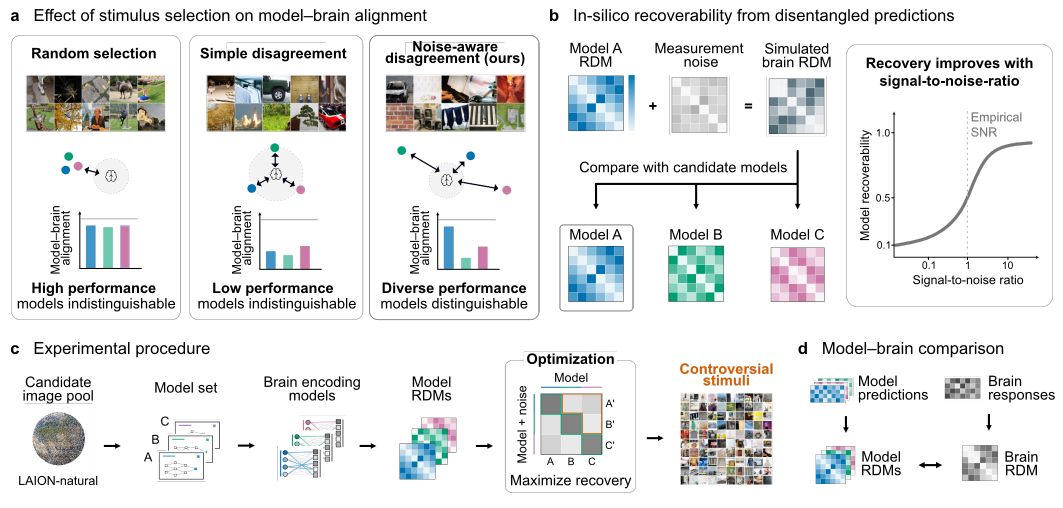}
    \caption{\textbf{Selecting controversial natural images to robustly discriminate between vision models.}
        \textbf{(a)} Random stimuli can yield similar model predictions and convergent alignment scores. Optimizing for disagreement alone can produce distinct but unreliable predictions, whereas noise-aware optimization selects distinct predictions that remain reliable under expected measurement noise.
        \textbf{(b)} Distinct model RDMs are insufficient if measurement noise removes their structure. We therefore seek distinct RDMs whose dissimilarity patterns remain measurable under noise and estimate in silico recoverability by treating each model as the data generator and comparing its expected noise-attenuated self-correlation with its correlations to competing noise-free RDMs.
        \textbf{(c)} Participant-specific encoding models project five candidate model sets into predicted brain-response space. A greedy search over 2--11 million LAION-natural images iteratively adds the candidate maximizing the minimum expected discrimination margin across models under expected measurement noise until 100 images are selected.
        \textbf{(d)} Five participants viewed the five 100-image controversial sets and 292 baseline photographs during 7T fMRI. We evaluate model--brain alignment using participant-specific evaluation encoding models based on data independent of stimulus selection.
        }
    \label{fig:problem_and_solution}
\end{figure}

Here, we instead hypothesize that the high apparent model--brain alignment of diverse models is a limitation of conventional stimulus sets, for which most models make similar predictions. As a consequence, no model can be identified as superior to the others. If this hypothesis is correct, then stimulus sets designed explicitly to elicit distinct predictions across models should reveal differences in model--brain alignment \citep{golan2026making} and could offer a path beyond the apparent saturation of current model comparisons.

We therefore aimed to construct such \emph{controversial} stimulus sets for models of human visual cortex. Previous work has explored the use of stimuli that distinguish competing models \citep{golan2020controversial,guo2023faceoff,hosseini2024universality,skrill2026decorrelation}, yet for this approach to successfully inform empirical model comparisons, it should meet three requirements. First, models should predict distinct patterns of cortical activity after their features have been flexibly mapped to brain responses. Second, these predicted differences should remain detectable in the face of noisy measurements. Third, the stimuli should distinguish models based on visual features that are relevant to humans and not exploit their adversarial susceptibility to differences in images that are largely imperceptible to humans.

To meet these requirements, we developed a computational framework that searches millions of natural photographs to find controversial image sets that make competing models' predictions of cortical representational geometry maximally distinguishable. This search intentionally avoids the creation of synthetic images that may exploit idiosyncrasies of artificial neural networks rather than rely on biologically relevant visual features. In simulations with noise calibrated to functional MRI data, these controversial image sets identified the model generating the responses much more accurately than randomly selected images. To test whether these model disagreements reveal differences in how well models predict human brain responses, we measured responses to the controversial images using multisession ultrahigh-field functional MRI. These images revealed pronounced differences among models that appear similarly aligned with human high-level visual cortex for randomly selected images. Beyond the improvements in model discriminability, we found that the predictive accuracy of models was substantially lower for controversial image sets, revealing a broader performance gap that was not visible with conventional image sets. These results extended to a wide range of models not used for image selection, revealing the impact of architecture and training data on model--brain alignment.

Together, these findings show that apparent model convergence on conventional image sets may mask both substantial differences among models and reliable cortical responses that the models fail to explain. More broadly, our results establish discrimination-guided experiments as a powerful approach to isolating the computational properties needed for better models of the human brain.  

\section*{A framework for selecting controversial natural image sets}
We applied our framework to models of human high-level visual cortex, where previous studies had found diverse networks to predict brain responses similarly well \citep{storrs2021diverse,conwell2024well,hosseini2024universality}. We selected five sets of 100 images (Supplementary Fig.~\ref{fig:stimulus_grids}): three for controlled comparisons isolating differences in architecture, training objective, and training data across five candidate models each; one for a comparison of six high-performing contemporary models; and one for a comparison combining all 21 tested models (Supplementary Table~\ref{tab:model_roster}).

In our selection framework, we aimed to find controversial stimuli \citep{golan2020controversial, golan2026making}, which are stimuli for which competing models make divergent predictions that can be tested against behavioral or brain data (Fig.~\ref{fig:problem_and_solution}a). To meet the three requirements outlined above, our stimulus-selection framework (i) targets differences in predicted cortical representations rather than the models' original feature spaces, (ii) optimizes model discriminability while taking into account noise, and (iii) selects controversial stimuli from a pool of millions of natural images rather than relying on synthetically generated images. In the following paragraphs, we explain how our framework addresses each requirement.

\paragraph{Accounting for model--brain mapping.} Rather than selecting individual controversial images \citep{golan2020controversial}, we sought sets of images for which models predict different representational geometries, characterized by representational dissimilarity matrices (RDMs) that capture pairwise dissimilarities among images. To ensure that these differences reflect predictions about cortical representations, we used mixed representational similarity analysis (mixed RSA) \citep{KhalighRazavi2017Fixed}. In contrast to traditional fixed RSA, mixed RSA computes model RDMs from cortical responses predicted by linear encoding models fitted on independent neural data. This reweighting and recombination of model features typically yields substantially higher model--brain alignment \citep{khalighRazavi2014IT,xu2021limits,storrs2021diverse,conwell2024well} (Supplementary Fig.~\ref{fig:laion_fmri_fixed_mixed}). Without reweighting, all deep neural network representations are substantially different from human brain representations, even for randomly chosen natural image stimuli. With this flexibility, model--brain alignment can approach a performance ceiling, but models also become more difficult to distinguish\citep{avitan2025Model}. Here we obtained the required model-to-brain mappings by fitting linear encoding models to predict voxel responses in human high-level visual cortex from each neural network's activations, using the large-scale 7T LAION-fMRI dataset \citep{zerbe2026laionfmri}.

\paragraph{Maximizing model recoverability under noise.} To meaningfully adjudicate between competing models of brain responses, an experiment must allow us to identify the correct model even in the face of noise. This motivated us to focus on model recoverability, which measures how reliably we can identify the data-generating model from simulated neural measurements (Fig.~\ref{fig:problem_and_solution}b). If a stimulus set cannot reliably distinguish models in realistic simulations, it cannot be expected to do so in vivo.

An intuitive approach to stimulus selection is to minimize correlations among the models' RDMs \citep{Groen2018Distinct,hosseini2024universality,peng2025synthesizing}. However, low or even negative correlations do not guarantee model recoverability under noise\citep{golan2026making} (Fig.~\ref{fig:problem_and_solution}a middle). For example, white noise images as experimental stimuli can yield nearly uncorrelated model RDMs, yet their predicted brain dissimilarities can vary so little that noise would overwhelm any small model-specific differences they elicit (Supplementary Fig.~\ref{fig:noise_stimulus_geometry}). Such nearly flat model RDMs, which assign almost the same dissimilarity to every image pair, could also arise when selecting natural images. Thus, stimulus selection must account not only for differences among model predictions, but also for whether these differences remain detectable under realistic noise levels (Fig.~\ref{fig:problem_and_solution}a right).

To account for noise in model recoverability, we calibrated an effective level of RDM signal-to-noise ratio using an independent fMRI dataset. Using an analytical approximation, we estimated how noise would attenuate correlations between simulated brain RDMs and the models' noise-free predicted RDMs. For each candidate image set, we considered each model in turn as the data generator and estimated its expected correlation advantage over the average of its competitors (Fig.~\ref{fig:problem_and_solution}b). We defined the model-identification margin as the expected advantage and scored each image set by the smallest margin across data-generating models, favoring image sets that distinguish even the hardest-to-identify model.

\paragraph{Searching natural photographs for controversial stimulus sets.} To minimize the risk of exploiting adversarial vulnerabilities that fail to transfer to brain measurements, we restricted stimulus selection to natural photographs. We searched millions of photographs from the web-scale LAION-natural dataset \citep{roth2025sample}, providing a large and diverse pool of candidate images (Methods, Fig.~\ref{fig:problem_and_solution}c). To construct stimulus sets, we used a greedy search procedure, iteratively adding the image that maximized the lowest model-identification margin of the extended stimulus set. We then refined each completed set by replacing individual images whenever doing so further increased this score.

\section*{Controversial stimuli improve in silico model recoverability}

\begin{figure}
    \centering
    \mainfigure{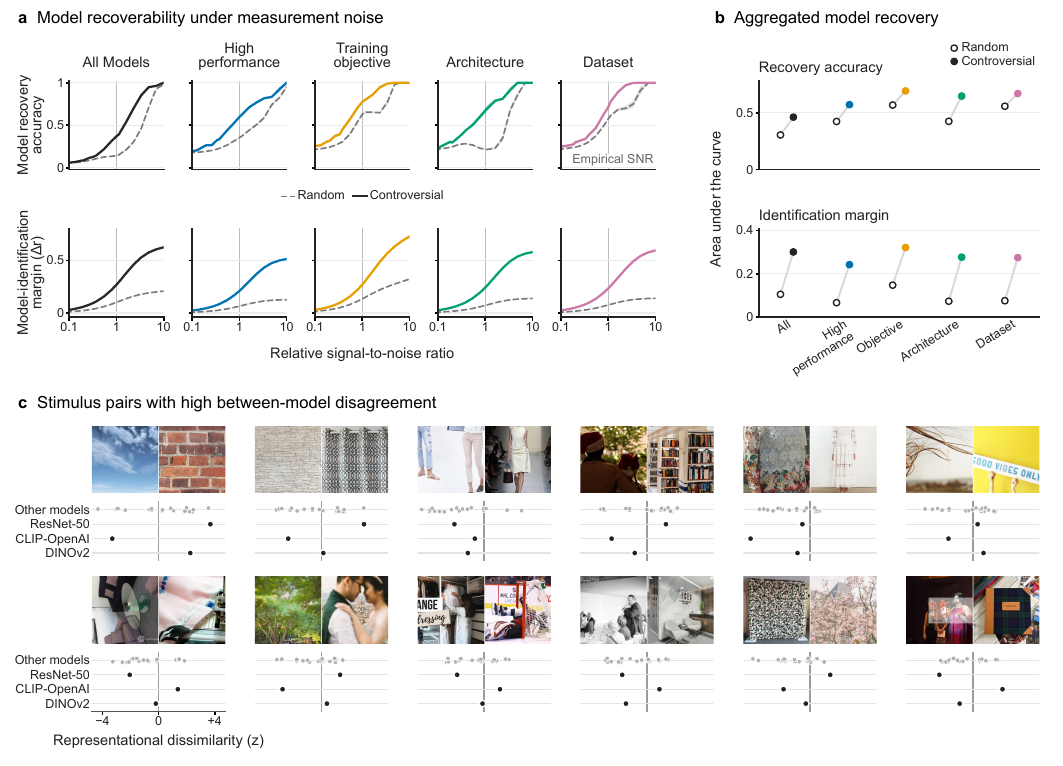}
    \captionsetup{skip=4pt}
    \caption{\textbf{Controversial stimuli improve model recovery under measurement noise.} \textbf{(a)} Recovery accuracy for experiments with 100 stimuli after independently refitting candidate models (top) and identification margin (bottom), the correct model's correlation advantage over mean alternatives. Colored solid curves show controversial sets; gray dashed curves show size-matched random sets. Vertical lines mark SNR calibrated to 7T fMRI of higher visual cortex. \textbf{(b)} Corresponding AUCs. Error bars and bands show $\pm1$ SEM across five participant-specific encoding spaces. \textbf{(c)} Twelve high-disagreement image pairs. Position shows the cosine distance between the two images in each model's feature space, z-scored across all image pairs of the All-Models set separately for each model, so that zero marks the model's average pair and larger values mark pairs the model represents as more dissimilar. Black points show ResNet-50, CLIP-OpenAI and DINOv2; gray points show remaining models.}
    \label{fig:selection_and_stimuli}
    \label{fig:insilico_unique}
    \label{fig:stimulus_overview}
\end{figure}

We next evaluated whether the selected images would allow us to identify which model generated noisy simulated brain responses. These simulations were carried out for each candidate model and across a wide range of measurement noise levels, with each model's mapping to brain responses fitted using independent training data. At each noise level, we measured model recovery accuracy as the percentage of simulations in which the data-generating model best predicted the noisy representational geometry on the 100 controversial images of a given set. We compared each controversial set against randomly sampled sets of 100 photographs from LAION-natural as a baseline. 

Controversial stimuli improved model recovery over random stimuli at all noise levels and in all five model comparisons (Fig.~\ref{fig:selection_and_stimuli}a,b). At the empirically calibrated fMRI noise level, mean recovery accuracy increased from $38.4\%$ with random images to $62.5\%$ with controversial images (increase of $24.1$ percentage points, 95\% CI: $22.7$--$25.5$), with gains in the five comparisons ranging from $13.6$ to $45.3$ percentage points (Supplementary Table~\ref{tab:results_participant_statistics}). Controversial stimuli also consistently increased the correlation advantage of the data-generating model over competing models across noise levels (Fig.~\ref{fig:selection_and_stimuli}a). This improved recoverability was accompanied by a substantial reduction in the similarity of model RDMs (Supplementary Fig.~\ref{fig:model_alignment_detail}a,b), yielding a drop in average model-to-model Pearson correlation from $0.843$ for random images to $0.348$ for controversial images (decrease of $0.494$, 95\% CI: $0.464$--$0.524$). Even though the selection procedure was optimized for mixed RSA fitted to the brain responses, this reduction transferred to unfitted fixed RSA, where average correlation dropped from $0.548$ to $0.095$. Fig.~\ref{fig:selection_and_stimuli}c~highlights 12 of the image pairs on which models disagreed most strongly, drawn from the stimulus set optimized for all models. Qualitatively, the models appeared to disagree on whether two images were similar in their semantic content or in their visual appearance. Consistent with this interpretation, we analyzed animate-inanimate category separation, one of the strongest semantic distinctions in human high-level visual cortex \citep{kriegeskorte2008matching,vanbree2026shared}. While all 21 evaluated models distinguished animate from inanimate images for conventional images, for controversial images, the 10 models trained on web-scale datasets still separated them, whereas the 11 models trained on ImageNet-1K showed almost no separation (Supplementary Fig. \ref{fig:model_disagreement_animacy}b,c). This suggests that part of the disagreement among models on controversial images arises because the models differ in how strongly they emphasize semantic content.

To assess how the individual components of our stimulus selection framework---optimizing directly in predicted brain-response space, using a large natural image candidate pool, and accounting for measurement noise---contributed to the improvement in model recoverability, we carried out an ablation study in which we systematically removed components. We found that removal of any one component reduced model recovery accuracy, and removing all three reduced the gain over random selection across all noise levels by $77.3\%$ (Supplementary Fig.~\ref{fig:selection_ablation}).

\section*{Controversial stimuli expose previously hidden alignment differences}

\begin{figure}
    \centering
    \mainfigure{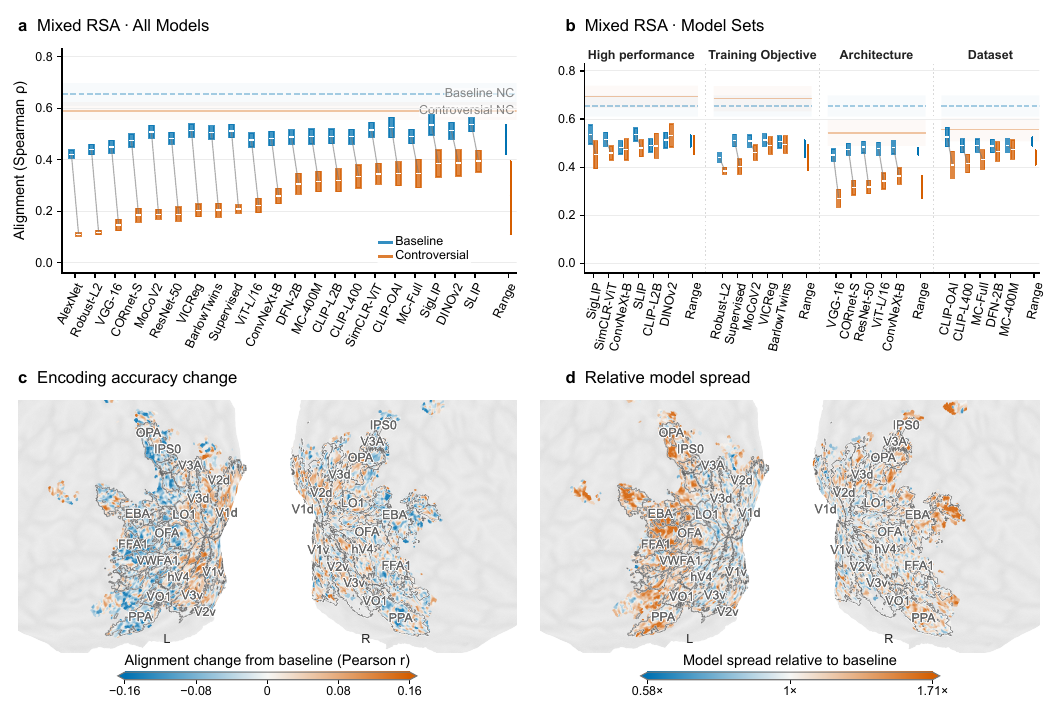}
    \caption{\textbf{Controversial stimuli reduce mean model--brain alignment and increase differences among models.}
        \textbf{(a)} Mixed RSA alignment for the set of all models after selecting, separately for each participant and model, the layer that maximized mixed RSA alignment on the shared LAION-fMRI set. Boxes show the mean (line) $\pm$ SEM across the five participants for each model, for same-session baseline (blue) and controversial (orange) stimuli. Gray lines connect the same model across conditions. Range bars mark the minimum, median and maximum of the model means in each condition.
        \textbf{(b)} Corresponding mixed RSA results for the four smaller model sets. In a--b, horizontal lines and bands show the corresponding mean noise ceilings and SEMs. Fixed RSA at the same selected layers is shown in Supplementary Fig.~\ref{fig:fixed_rsa_scanner}.
        \textbf{(c)} Voxelwise encoding-accuracy change, calculated as controversial minus baseline Pearson $r$, averaged across models.
        \textbf{(d)} Voxelwise model-score spread relative to baseline: controversial spread divided by mean baseline spread, with spread defined as the median absolute pairwise difference among model scores. Both maps show participant sub-05 for the 21-model All-Models set. Baseline statistics were calculated within each of 100 size-100 image draws before averaging. Negative values in c indicate lower encoding accuracy; values above $1\times$ in d indicate greater model-score spread. The color scale in d is logarithmic. Color limits were selected to contain at least 95\% of finite surface values. The voxelwise encoding models are described in Supplementary Table~\ref{tab:results_regional_statistics}.}
    \label{fig:brain_alignment}
\end{figure}

Having established that the selected stimuli improve model recovery in silico, we next asked whether they reveal measurable differences in model--brain alignment across models. If, for new empirical brain data, the models all fail to predict brain responses on the image relationships they disagree about, alignment should decrease similarly for all models. If, however, the stimuli expose brain-relevant differences among models, some models should retain alignment while others lose it. To answer this question, we collected brain responses to both our controversial stimuli and a separate set of 292 natural images as a baseline, using 7T fMRI in the same participants and experimental design as in LAION-fMRI \citep{zerbe2026laionfmri} (Fig.~\ref{fig:experiment_design}a, b). The baseline images were real-world photographs randomly drawn from volunteer contributors' camera rolls, to ensure these images had not been used in the training of any neural network model. We evaluated both conditions using mixed RSA, with encoding models fitted on LAION-fMRI data not used for stimulus selection (Fig.~\ref{fig:problem_and_solution}d). 

\paragraph{Lower overall alignment and larger differences among models.}
As expected, model--brain alignment in the baseline condition was similarly high across all 21 models (average model--brain RDM correlation of $\rho=.492$, with median pairwise model differences of only $.033$), replicating the established challenge of model discriminability on brain-fitted models \citep{conwell2024well}. On controversial stimuli, however, the model--brain alignment differed substantially across models. For the stimulus set optimized on all models, average mixed RSA model--brain alignment decreased to $\rho=.263$ (absolute decrease of $.230$, 95\% CI: $.198$--$.261$; two-sided paired $t$-test across participants, $t(4)=20.2$, $p=3.5\times10^{-5}$), almost half of the average baseline alignment (Fig.~\ref{fig:brain_alignment}a). At the same time, differences among models became larger: the median absolute difference among model--brain alignment scores increased by a factor of $3.04$ over the baseline. Both the overall decrease in model--brain alignment and amplification of model differences were consistent across model sets (Fig.~\ref{fig:brain_alignment}b; $.032$--$.230$ decrease in model--brain alignment across the five sets, and $1.57$--$3.04$ increase in median absolute model difference). These changes were also largely confined to high-level visual cortex, with early visual cortex even showing an increase in alignment and almost unchanged model differences (Fig.~\ref{fig:brain_alignment}c,d; see Supplementary Table~\ref{tab:results_regional_statistics} for regional summaries). To test whether reduced overall alignment and amplified differences among models also translate to non-fitted model comparisons, we conducted fixed RSA comparisons, which also showed lower mean alignment yet no consistent increase in the differences in model--brain alignment among models (Supplementary Fig.~\ref{fig:fixed_rsa_scanner}), potentially reflecting a floor effect.

\paragraph{Controversial stimuli separate previously equivalent models.}
Having found that controversial stimuli increase the differences in model--brain alignment across models, we next examined how they affected model rankings and the reliability of pairwise model comparisons. We ranked the 21 models used for stimulus selection by their model--brain alignment on controversial images and, separately, on baseline images. The two rankings were positively correlated (Spearman's $\rho=.734$ for noise-ceiling-normalized mixed RSA), indicating that models with higher alignment on the baseline images tended to retain higher alignment on controversial images. At the same time, the number of model pairs that were significantly different increased substantially. We counted the model pairs whose alignment differed significantly across bootstrap resamples of the images (Benjamini--Hochberg corrected, $q<.05$) and compared the count in the controversial set with the counts in size-matched subsets of the baseline images. Controversial stimuli significantly separated 71.9\% of the 210 model pairs, compared with a median of 27.1\% for baseline subsets (one-sided rank $p=.001$; Supplementary Fig.~\ref{fig:model_pair_separation}). Examining individual model pairs, we found that 107 were significantly separated by controversial stimuli but not by more than half of the baseline subsets, whereas only four model pairs showed the reverse pattern. Thus, while the ranking of models was largely preserved, controversial stimuli made many of the differences among them reliable, allowing us to ask which model properties these differences reflect. 

\paragraph{The largest differences are associated with training data.}
Among the 21 models used for stimulus selection, the clearest distinction was between models trained on ImageNet-1K (1.3M images) and those trained on large, web-scale datasets (15M to 10B). All web-scale models---including both vision--language (such as SigLIP, SLIP, and CLIP) and self-supervised models (DINOv2)---ranked higher than the ImageNet-1K models, and controversial stimuli separated all 110 pairs combining one model of each kind. Although all models aligned worse with the brain than on baseline images, the best-performing web-scale models (such as DINOv2, SLIP, and SigLIP) retained 79--83\% of their noise-ceiling-normalized baseline alignment, whereas the lowest-ranking ImageNet-1K models retained only 29--30\%. By contrast, architecture and training objective played a much smaller role. Even though nine of the ten web-scale models were large vision transformers, a similar vision transformer trained on ImageNet-1K (ViT-L/16) had reliably lower alignment than every web-scale model. Likewise, varying the training objective across ImageNet-1K ResNet-50 models did not separate supervised from self-supervised training, with only adversarial training reducing alignment further. Among ImageNet-1K models, alignment also varied by architecture, but these differences were much smaller than the gap among training datasets. ConvNeXt-B retained the most alignment of all ImageNet-1K models, but was still separated from every web-scale model.

\begin{figure}
    \centering
    \mainfigure{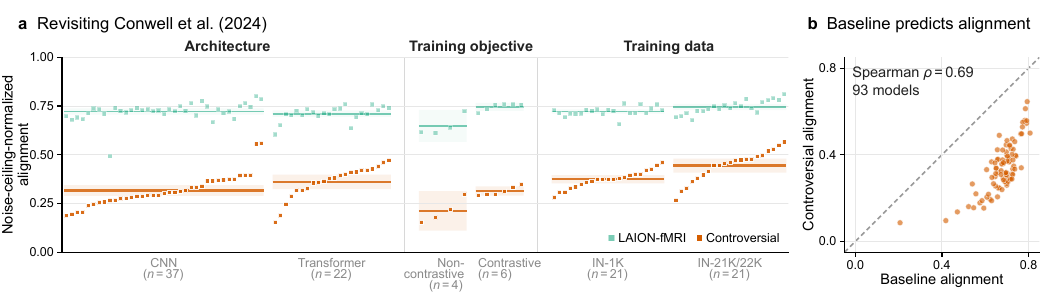}
    \caption{\textbf{Controversial images preserve broad model ordering while changing differences among model groups.}
        \textbf{(a)} Model--brain alignment for comparisons of architecture, training objective, and ImageNet training data. Small squares show model means across the five participants for the held-out LAION-fMRI image set and controversial images. Horizontal lines and pale bands show group means and model-level 95\% confidence intervals. Scores are divided by each participant's condition-specific within-participant noise ceiling before averaging. The LAION-fMRI ceiling uses the same 1{,}000 size-100 held-out image draws as the model scores. The architecture comparison includes 37 convolutional networks and 22 transformers, the training-objective comparison includes four non-contrastive and six contrastive models, and the training-data comparison includes 21 matched model pairs.
        \textbf{(b)} Noise-ceiling-normalized mixed RSA alignment for the 93-model evaluation set, excluding Taskonomy checkpoints. Each point shows the mean alignment of one model across five participants. The dashed line shows equal alignment for baseline and controversial images.}
    \label{fig:model_comparisons}
\end{figure}

\paragraph{Model families tied on conventional image sets diverge on controversial stimuli.}
To test whether these conclusions extend to models not included in the stimulus selection procedure, we evaluated how well 93 models from the collection of \citet{conwell2024well} predicted the fMRI responses to the stimulus set optimized for all 21 models. These 93 models vary in training dataset, objective, and architecture. As with the models used for stimulus selection, mixed RSA alignment was lower on controversial than baseline images for every model (mean noise-ceiling-normalized alignment of $.341$ versus $.678$; decrease of $.337$, 95\% CI: $.233$--$.441$), differences among models increased (by a factor of $1.46$), and the ranking of models was again largely preserved (Spearman's $\rho=.694$ for mixed RSA; Fig.~\ref{fig:model_comparisons}b).

Using the same models as \citet{conwell2024well} also allowed us to revisit the group-level comparisons that they made on the Natural Scenes Dataset (NSD)\citep{allen2022nsd}. Conwell and colleagues found no clear advantage of larger training datasets (ImageNet-21K versus ImageNet-1K), nearly equivalent alignment for convolutional neural networks (CNNs) and transformers, and higher alignment for contrastive than for non-contrastive self-supervised models. We tested whether these comparisons change on controversial images, using held-out LAION-fMRI images as the baseline (Fig.~\ref{fig:model_comparisons}a). Training data had the largest effect: the advantage of ImageNet-21K over ImageNet-1K models was small on the baseline images (.624 versus .605) but more than twice as large on the controversial images (.268 versus .226; interaction $t(20)=3.16$, adjusted $p=.007$; Supplementary Table~\ref{tab:results_model_family_statistics}). Controversial images also separated model architectures, as convolutional networks and transformers had nearly identical mean alignment on the baseline ($.605$ versus $.596$), but transformers outperformed CNNs on average on the controversial set (.217 versus .190), even though the two individual models with the highest score were modern CNNs (ConvNeXt-L and ConvNeXt-B). For training objective, contrastive models had higher alignment than non-contrastive models on both the held-out LAION-fMRI image set (.625 versus .543) and controversial images (.188 versus .128), and this difference was slightly smaller on controversial images (interaction $t(8)=-2.66$, adjusted $p=.029$). 

These comparisons show that diagnostic stimuli can change the strength of model-group differences even when broad model ordering is preserved. However, because the controversial stimuli were selected specifically to distinguish model predictions, they may also differ systematically from baseline or LAION-fMRI images in ways that themselves reduce model--brain alignment. We therefore next asked what explains the decrease in alignment. 

\section*{Explaining the decrease in model--brain alignment}\label{sec:stimulus_properties}
We considered three ways in which properties of the controversial images or our analysis could result in lower model--brain alignment. First, these images might differ from randomly selected images in ways that make responses to them harder to predict for any model. Second, the controversial images might evoke less reliable brain responses, which would lower alignment for every model alike. Third, the encoding models, which were fitted on LAION-fMRI images, might not generalize to the controversial images. 
\begin{figure}
    \centering
    \mainfigure{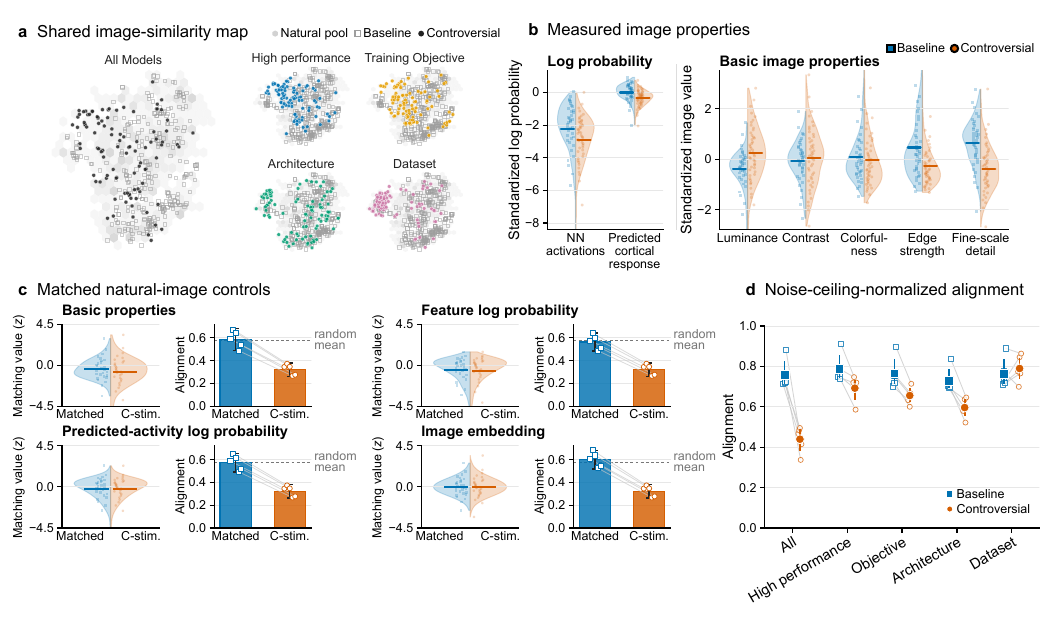}
    \caption{\textbf{Measured image properties and response reliability do not explain the alignment decrease.}
        \textbf{(a)} Baseline and controversial images within a common CLIP-L2B map, with the 1{,}121 non-OOD images from the layer-selection set shown as the reference density.
        \textbf{(b)} Baseline and controversial distributions of image log probability in model-feature and predicted brain-response spaces, together with five basic image properties; higher log probability means more probable images. For each image, log probabilities were standardized relative to the encoding-training images and averaged across 105 participant--model combinations. Basic image properties were standardized across the combined baseline and controversial image pools.
        \textbf{(c)} For each matching space, standardized marginal distributions for matched natural controls and controversial images are shown alongside participant-paired mixed RSA alignment for the two image sets. Bars and intervals are participant means and 95\% confidence intervals; the dashed line is the mean alignment of random held-out controls.
        \textbf{(d)} Noise-ceiling-normalized mixed RSA alignment for baseline and controversial images across the five selected model sets. Open marks are participants; filled marks and intervals are participant means and 95\% confidence intervals.}
    \label{fig:image_controls}
\end{figure}
The controversial and baseline stimuli occupied largely overlapping regions of CLIP embedding space when considered alongside the 1{,}121 non-OOD images of the shared LAION-fMRI set (Fig.~\ref{fig:image_controls}a), but they differed in several basic image statistics. Controversial stimuli were overall brighter and had higher contrast, less pronounced edges, and less fine-scale detail than baseline stimuli (Fig.~\ref{fig:image_controls}b). They were also less typical of the images the encoding models were trained on. Under density models fitted to the representations of those training images, controversial stimuli received lower log probability on average than baseline stimuli, both for their model features and for the brain responses the encoding models predicted from them (Fig.~\ref{fig:image_controls}b).

\paragraph{Measured stimulus properties do not explain the alignment decrease.}
To test whether these differences explained the alignment decrease, we constructed size-matched control sets of held-out natural images, each matched to the controversial images on one of the following measures: basic image properties, stimulus likelihood in raw model-feature space, stimulus likelihood in predicted brain-response space, or the first 20 principal components (PCs) of each model's feature representation (Methods). If a distribution shift caused the alignment decrease, the control set matched on it should show alignment closer to that of the controversial stimuli than to that of unmatched held-out images. In this analysis, which used encoding models refitted on 80\% of each participant's LAION-fMRI images so that the remaining 20\% could serve as held-out controls, alignment averaged $\rho=.575$ on random held-out images and $\rho=.322$ on controversial images. Matching on stimulus likelihood was close in both raw model-feature and predicted brain-response space, yet the matched controls remained highly aligned ($\rho=.563$ and $\rho=.573$, exceeding controversial stimuli by .241 and .252; Supplementary Table~\ref{tab:results_participant_statistics}). Low-level image properties and feature PCs could not be matched as closely, but these controls also remained highly aligned ($\rho=.587$ and $\rho=.598$, exceeding controversial stimuli by .265 and .276; Fig.~\ref{fig:image_controls}c). Changes in low-level image statistics or stimulus typicality therefore do not account for the alignment decrease.

\paragraph{Lower response reliability does not explain the alignment decrease.}
An alternative explanation is that controversial stimuli evoke noisier brain responses. The within-participant noise ceiling was indeed lower for three of the five controversial sets (by .064 to .111 for the All-Models, Architecture, and Training-Dataset sets). After dividing each alignment score by its corresponding noise ceiling estimate, however, mixed RSA alignment for the All-Models set remained lower for controversial than for baseline images by 0.319 (95\% participant-bootstrap CI 0.24--0.41; Fig.~\ref{fig:image_controls}d). Differences in response reliability therefore do not account for the decrease either.

\paragraph{Poor generalization of encoding models does not explain the alignment decrease.}
We next tested whether the decrease in alignment could be explained by limited generalization of the encoding weights used. As shown above, the controversial images were less typical of the LAION-fMRI images that the encoding models were fitted on. The alignment reduction could then arise because the linear mapping from model features to brain responses does not transfer to the controversial images, even if the model features themselves contain the relevant information. If so, adding controversial images to the data used to fit the encoding models should partly restore model--brain alignment. To test this, we refitted the encoding models with responses to a subset of controversial images included in the training set, varying the weight of these images relative to the LAION-fMRI images, and evaluated the resulting encoding models on held-out controversial images. For the All-Models set, held-out controversial-image alignment rose only from $\rho=.272$ to a maximum of $\rho=.281$ and remained far below baseline at every weight tested (Supplementary Fig.~\ref{fig:encoding_model_target_weight}), while differences among models stayed above baseline throughout (at least $2.04$ times baseline). A possible generalization failure of the encoding models therefore does not explain the alignment decrease. 

\paragraph{The alignment gap reflects structure that no tested model accounts for.}
With these alternative explanations unlikely, the reduction in alignment can be interpreted in two ways. As the controversial stimuli were selected for model disagreement, not all models can be correct on all of them, even if a combination of models contained all required features. Individual models might then capture complementary aspects of cortical response structure, meaning that their combined predictions could account for structure that each model alone misses. Alternatively, the corresponding brain responses could contain structure that is not captured by any of the evaluated models. To adjudicate between these interpretations, we combined the 21 encoding models into a single stacked encoding model \citep{breiman1996stacked,lin2024stacked}. For each voxel, the stacked model linearly combined individual models' predictions using weights estimated from cross-validated predictions on the LAION-fMRI images used to fit the encoding models. For the All-Models set, the stacked model left $49\%$ of the reliable neural structure unexplained, compared with $24\%$ for baseline stimuli (increase of 24.7 percentage points, 95\% CI: $-2.3$–51.8, higher in all five participants; Supplementary Fig.~\ref{fig:model_space_residuals}). The decrease in alignment therefore suggests reliable structure in the brain-response geometry not captured by any of the targeted models, alone or in combination.

\section*{Discussion}
We tested whether the apparent convergence in model--brain alignment on conventional image sets conceals meaningful functional differences among competing models of human visual cortical representation. To this end, we searched millions of natural photographs for stimulus sets that make competing models' predictions of cortical representational geometry distinguishable despite noise. Comparing model predictions with measured brain responses exposed significant differences in model--brain alignment among models that previously appeared nearly indistinguishable. At the same time, model--brain alignment decreased across all evaluated models, including those not used for stimulus selection. Together, these findings challenge the notion that current models can explain human visual representations, revealing a much larger gap among their predictions and human visual cortex than conventional evaluation suggests. More optimistically, our results also demonstrate that brain-activity measurements reveal significant and substantial differences in model-predictive performance that can drive theoretical progress when stimuli are selected for model comparison.

\paragraph{Universal versus idiosyncratic model representations.}

Recent work has found that representational components shared across neural networks are, on average, more predictive of primate visual responses than model-specific components \citep{hosseini2024universality,chen2025universal,mahner2026universal}. These previous findings are consistent with the Platonic Representation Hypothesis, which proposes that sufficiently capable models converge toward a shared representation of the world \citep{huh2024platonic}. While our in silico results indicate that the current models are still meaningfully distinct in their representations, our findings do not refute this hypothesis, since it is possible that future models will show convergence also for stimuli considered controversial in our experiments.

A different interpretation of the apparent convergence in model--brain alignment is the ``Anna Karenina'' analogy, according to which only representational components shared across different models are responsible for their alignment with brain representations \citep{hosseini2024universality}. In its strongest form, this interpretation predicts that controversial stimuli should cause all models to fail equally. Even though our results showed that controversial stimulus sets reduced the measured alignment across all models, these stimuli \emph{amplified} differences in model--brain alignment rather than diminishing them, with some models retaining much of their alignment and others losing most of it. Thus, these results contradict this strong interpretation of the Anna Karenina account.

\paragraph{From decorrelated predictions to reliable model discrimination.}
Stimuli chosen to make models disagree have been used before \citep{golan2020controversial,Groen2018Distinct,guo2023faceoff,hosseini2024universality,peng2025synthesizing,skrill2026decorrelation}, yet disagreement alone does not guarantee that competing models can be distinguished experimentally. Indeed, previous natural-image comparisons revealed a shared failure to discriminate competing models in brain responses \citep{hosseini2024universality}. In contrast, our framework explicitly addresses this challenge by approaching stimulus selection as a problem of model identifiability in the face of measurement noise. Other recent work demonstrated that model-optimized synthetic image perturbations translated partially into neural modulation in macaques\citep{prince2026parametric}, yet differences in neural alignment under such perturbations need not generalize to natural images, as suggested by the absence of a corresponding advantage for adversarially robust models in our experiments. Our framework avoids the risk of exploiting adversarial perturbations by restricting selection to unmodified natural photographs. Our ablation analyses demonstrate three factors that jointly contribute to improved model recovery: (1) optimizing disagreement in predicted cortical response space instead of original model-feature space, (2) accounting for representational differences that would be obscured by measurement noise, and (3) prospectively searching millions of natural photographs, rather than retrospectively relying on limited, previously measured stimulus sets or on generated synthetic images. Empirically, the resulting stimuli revealed significant differences in 71.9\% of model comparisons, compared with 27.1\% on baseline images, and some models retained much higher alignment than others. Thus, by revealing substantial differences among a broad range of models with natural photographs, our framework provides a principled approach to discriminating competing accounts of human visual cortex.

\paragraph{Beyond general-purpose benchmarks.}
The success of the Neuroconnectionist research program depends on experiments that induce sufficiently distinct predictions from competing accounts of brain computation. Our findings demonstrate that the apparent convergence in model--brain alignment across diverse models is a consequence of the specific choice of stimuli used in evaluating these models. On controversial natural images, models differed substantially more in brain alignment, even as overall alignment declined. This decrease could not be explained by changes in neural response reliability, differences in stimulus-level properties like luminance or contrast, or the extent to which images differed from the encoding models' training data distribution. Together with the substantial unexplained variance in brain responses, these results therefore demonstrate that current models are more limited in explaining human cortical responses than previously assumed and that explaining this structure will likely require new models altogether.

Importantly, the finding that some models retain more brain alignment than others is not a natural consequence of our stimulus selection procedure. While in our simulations, one candidate is the true model by construction, all models could fail equally when tested against empirical brain responses \citep{hosseini2024universality}. Instead, we found that some models retained substantially more alignment than others. While the overall ranking of models remained largely preserved, controversial stimuli amplified differences among models and, importantly, altered comparisons of broader model families. In our comparison of the 21 models used for stimulus selection, models trained on web-scale datasets retained most of their model--brain alignment, whereas models trained on ImageNet-1k lost the majority of theirs. In models not used for selection, transformers (along with ConvNeXt CNNs) performed substantially better than traditional CNNs, and the advantage of larger training datasets more than doubled. At the same time, even the best models had substantially reduced model--brain alignment on controversial stimuli, leaving about half of explainable variance unaccounted for. These findings demonstrate how targeted stimulus selection can provide stronger empirical constraints for the development of more brain-aligned models, thereby allowing researchers to guide the development of better computational accounts of human brain function. 

\paragraph{Future directions.}

Our findings suggest several directions for future work. While our framework identified stimuli that successfully differentiate models, it also exposed limitations shared across all tested models. Why do some models predict cortical responses better than others, and what properties explain their common failures? Visual inspection of the images and their predicted similarities suggests that models may differ in how they prioritize visual appearance versus semantic information (Fig.~\ref{fig:insilico_unique}c). In conventional photographs, these properties are often correlated, allowing models that rely on different information to make similar predictions. By selecting stimuli that elicit model disagreement, our framework may break this correlation, revealing differences in how models represent information relative to the human brain. Future experiments using controlled manipulations of these images could help identify the factors underlying both differences among models and their shared limitations. 

Our findings also raise a broader methodological question about how AI models should be evaluated in general, irrespective of their match to the human brain. Large-scale benchmarks have become essential for establishing predictive performance, yet as they become increasingly saturated, their utility for evaluating models and guiding model development decreases. As we saw in this work, models that appear similar on standard benchmarks can be extremely different when evaluated under the right conditions, which has strong implications for questions of AI safety and alignment. Given the rapid development of current state-of-the-art AI models, the conditions that make models disagree will be in constant flux, and finding them could become increasingly difficult. This motivates the use of our framework in an automated and iterative fashion, where competing models guide the selection of diagnostic stimuli, and where the resulting failures guide further model development. 

\bibliographystyle{unsrtnat-doi-or-url}
\bibliography{references}

\section*{Methods}\label{sec:methods}
\subsection*{Study overview and participants}
We used two fMRI datasets collected from the same five participants. We fitted two sets of linear encoding models using the previously acquired LAION-fMRI \citep{zerbe2026laionfmri} dataset. These models mapped network features to predicted responses in high-level visual cortex. Selection encoding models guided the search for controversial images. Evaluation encoding models, fitted on a separate image set, provided predictions for the final model--brain comparison. We measured responses to the selected images and independently chosen baseline images in three new sessions per participant. These test images were excluded from encoder fitting and layer selection in the primary analysis.

\methodpara{Participants}
All five participants were right-handed women aged 22--33 years, had normal visual acuity ($\leq 0.1$~logMAR) and normal color vision (Ishihara score 14/14). The study was approved by the Ethics Committee of the Medical Faculty of Leipzig University (reference number 127/22-ek). All participants provided written informed consent before participation.

\subsection*{LAION-fMRI}\label{subsec:laionfmri}
\methodpara{Dataset overview}
We used the 150 main image-viewing sessions (ses-01\,--\,ses-30 per participant) of LAION-fMRI \citep{zerbe2026laionfmri}, a densely sampled 7\,T fMRI dataset of human brain responses to visual images. The stimulus set comprised 25{,}052 distinct images. Each participant viewed 6{,}204 images: 1{,}492 shared images (seen by all five participants) and 4{,}712 unique images (seen by that participant only).

\methodpara{Stimulus composition and repetitions}
The 1{,}492 shared images of LAION-fMRI contained 641 LAION-natural \citep{roth2025sample} photographs, 240 THINGSplus \citep{stoinski2024thingsplus} object photographs, 240 images from the Natural Scenes Dataset \citep{allen2022nsd}, and 371 out-of-distribution stimuli such as visual illusions, Gabor patches, shapes, cropped objects, and unusual natural scenes or objects (e.g., objects in implausible contexts or with atypical shape or color). The 641 LAION-natural and 240 THINGSplus images were repeated 12 times, whereas the 240 Natural Scenes Dataset and 371 out-of-distribution images were repeated four times. Each participant's 4{,}712 unique images contained 4{,}246 LAION-natural photographs, 144 THINGS\citep{hebart2023things} images, and 322 THINGSplus images, all repeated four times.

\methodpara{Experimental design}
During the main LAION-fMRI sessions, images were presented in an event-related continuous-recognition task in which participants indicated whether each image was new or had appeared previously in the same or an earlier session. Each session comprised 12 functional runs containing 87--89 image trials and 7--8 blank trials per run. A small red fixation dot remained visible throughout each run. Trials lasted 3\,s, with an image displayed for 2.5\,s followed by a 0.5\,s inter-stimulus interval. Blank trials had identical timing but contained no image, and were pseudo-randomly distributed within each run. Images were distributed across sessions randomly and their repeated presentations pseudo-randomly: Each image appeared at least twice within one session, but never more than three times per session and never on consecutive trials. For images repeated four times, one of the two remaining presentations occurred within five sessions of the within-session pair. Eight images per participant received one fewer presentation than planned, with 2--5 images losing their within-session repeat. All available image presentations were retained for the present analyses.

\methodpara{MRI acquisition and preprocessing}
Functional data were acquired at the Max Planck Institute for Human Cognitive and Brain Sciences on a 7\,T Siemens MAGNETOM Terra.X scanner with an 8-transmit/32-receive head coil. The three-echo EPI acquisition used a repetition time of 1.9\,s, echo times of 11.00, 28.82, and 46.62\,ms, 1.8\,mm isotropic voxel size, a flip angle of $60^\circ$, 72 slices, multiband factor 3, and in-plane acceleration factor 3. Primary analyses used the preprocessed second-echo data (TE = 28.82\,ms), because the optimally combined multi-echo derivatives were not yet available when the stimulus-selection encoding models were fitted. The main-session second-echo data were processed with the same preprocessing pipeline described below for the controversial-stimulus sessions, including slice-timing correction and temporal upsampling, gradient- and susceptibility-distortion correction, motion correction, within- and across-session alignment, structural alignment, and one final spatial interpolation \citep{zerbe2026laionfmri}.

\methodpara{Response estimates}
Single-trial response estimates were obtained from the preprocessed echo-2 data with GLMsingle \citep{prince2022glmsingle}. Analyses used the TYPED beta estimates (\texttt{TYPED\_FITHRF\_GLMDENOISE\_RR}), which include voxelwise HRF fitting from a library of 20 candidate HRFs, GLMdenoise nuisance regressors, and fractional ridge regression. Betas were z-scored within session. Analyses requiring one response pattern per stimulus averaged all available presentations, whereas split-half reliability used the trial-level estimates.

\subsection*{Region of interest (ROI)}
\methodpara{Primary ROI}
Primary analyses used a high-level visual ROI defined as the intersection of a leave-one-run-out cross-validated visual-response map and a probabilistic anatomical atlas mask \citep{glasser2016multimodal}. The response map was computed from the GLMsingle single-trial betas of all main-session LAION-fMRI runs of a participant, z-scoring betas across trials within each run. For voxel $v$ and run $r$, let $c_{vr}$ denote the mean z-scored response to image trials minus the mean z-scored response to blank trials in that run. Let $\bar{c}_{v,-r}$ denote the same difference computed from the pooled trials of all other runs. We defined
\[
S_v=\frac{1}{R}\sum_{r=1}^{R}\operatorname{sign}(\bar{c}_{v,-r})c_{vr},
\]
where $R$ is the number of runs. $S_v$ is a cross-validated estimate of the amplitude of the voxel's reproducible image-versus-blank response. The sign is estimated from the other runs and the magnitude from the held-out run, so the two factors are statistically independent. For a voxel without a consistent response, the sign is unrelated to the held-out value and $S_v$ has an expected value of zero. For a voxel with a consistent response, $S_v$ approaches the absolute size of that response.  The functional map contained voxels with $S_v>0.2$. The atlas mask comprised bilateral high-level visual parcels MST, V8, FFC, LO1--3, PIT, MT, PHA1--3, VMV1--3, V4t, FST, and VVC. The probabilistic HCP-MMP atlas was warped from MNI space into each participant's functional space, each parcel was thresholded at a parcel-membership probability of 0.2, and the parcels were combined by union. The final ROI contained atlas-mask voxels with $S_v>0.2$, yielding 3,955, 3,892, 3,926, 3,790, and 3,024 high-level visual voxels for sub-01, sub-03, sub-05, sub-06, and sub-07, respectively.

\subsection*{DNN model sets}

We evaluated five deep neural network model sets. Three controlled sets isolate distinct sources of variation: \textbf{architecture} (5 models; fixed supervised objective and ImageNet-1K, varying architecture), \textbf{training objective} (5 models; fixed ResNet-50 and ImageNet-1K, varying learning signal), and \textbf{training dataset} (5 models; fixed ViT-L/14 and CLIP image--text objective, varying corpus). A fourth \textbf{High performance} set contains six contemporary models with high predictive performance without controlling for architecture, objective, or training data. The pooled \textbf{All-Models} set contains the 20 distinct models in the union of these four sets and AlexNet \citep{krizhevsky2012imagenet}, which competed only in this set (21 models). The controlled axes follow the inductive-bias decomposition of \citet{conwell2024well}. Exact model identities, feature layers used for stimulus selection, and layer-output aggregation method are listed in Supplementary Table~\ref{tab:model_roster}.

\subsection*{Selection encoding models}

Selection encoding models mapped model features to predicted high-level visual response patterns, which were used to select controversial images. During stimulus selection, each model used one prespecified late feature layer: transformer outputs used the CLS token, and convolutional models used the pooled or flattened layer output listed in Supplementary Table~\ref{tab:model_roster}.

Ridge regressions were trained on sub-01's response estimates for the 1{,}492 LAION-fMRI images shared across participants. Ridge alpha values were selected separately for each voxel from 20 logarithmically spaced values between 0.1 and $10^6$. We used  leave-one-out cross validation on the training half of each of five random 50/50 partitions (seed 42), took the median selected alpha per voxel across partitions, and refitted each encoding model on all 1{,}492 images. 

\subsection*{Controversial stimulus selection}

\methodpara{Candidate pool and RDM representation}
The stimulus selection procedure extends the controversial-stimulus framework of \citet{golan2020controversial} from gradient-based image synthesis to selection of controversial image sets from a large pool of natural images. Candidate images were drawn from LAION-natural \citep{roth2025sample}. Candidate-pool sizes varied with the feature-storage requirements of each model set: 2{,}176{,}974 images for All-Models, 9{,}830{,}400 for Architecture, 7{,}864{,}320 for Training-Objective, 10{,}313{,}862 for High performance, and 11{,}234{,}742 for Training-Dataset. For an image set $S$ with $n$ images and a model set with $M$ models, we represented each model $i$ by an RDM vector $\mathbf{d}_i(S)$ containing the $n(n-1)/2$ unique pairwise cosine distances among its predicted cortical response patterns.

\methodpara{Noise-aware discrimination objective}
Low correlations among model RDMs do not ensure model discrimination if measurement noise obscures their differences \citep{golan2026making}. We therefore selected images to increase the expected correlation advantage of each possible data-generating model over its competitors under additive Gaussian RDM noise. Let $C_{ij}(S)$ be the Pearson correlation among the noise-free RDMs of models $i$ and $j$.

For each representation space and model, we calibrated the Gaussian RDM-noise variance $\sigma_i^2$ on 1{,}000 candidate-pool images so that the mean Pearson correlation between the noise-free RDM and 100 noisy realizations was 0.46. Raw-feature calibration used a seed-42 sample without replacement for each model; each participant-specific encoding calibration used the first 1{,}000 candidate records after applying that participant's encoding model. We selected the variance by bisection, using at most 20 iterations and an absolute correlation tolerance of 0.001. The target value of 0.46 reflects how well brain RDMs agree among individuals in an independent fMRI dataset, the Natural Scenes Dataset (NSD) \citep{allen2022nsd}. To obtain it, we used the four NSD participants who completed all 40 sessions, averaged the three repetitions of each of the 1{,}000 shared images, restricted the responses to ventral and lateral visual-stream voxels with a repetition-based noise-ceiling signal-to-noise ratio above 0.2, and computed correlation-distance RDMs. The Pearson correlation between the RDMs of two participants averaged 0.46 across the six participant pairs (range 0.33--0.59) and was the same for random 100-image subsets (mean 0.46). Because this value compares two noisy RDMs rather than a noise-free and a noisy one, using it as the noise-free--noisy target assumes more measurement noise than the between-participant agreement implies: under independent noise of equal size in each participant, the corresponding noise-free--noisy correlation would be $\sqrt{0.46}\approx0.68$. The target also treats individual differences among participants as measurement noise.

The calibrated noise variance remained fixed during selection. For each selected-plus-candidate image set, we recomputed the signal variance $V_i(S)=\operatorname{Var}(\mathbf{d}_i(S))$ across image-pair dissimilarities. The resulting attenuation factor was
\[
a_i(S)=\sqrt{\frac{V_i(S)}{V_i(S)+\sigma_i^2}}.
\]
Adding noise to the data-generating RDM while keeping candidate-model RDMs noise-free gives an approximate expected self-correlation of $a_i(S)$ and an approximate expected correlation with competitor $j$ of $a_i(S)C_{ij}(S)$. We therefore used the following approximation to the expected correlation advantage over the other models:
\[
u_i(S)=a_i(S)\left[1-\frac{1}{M-1}\sum_{j\ne i}C_{ij}(S)\right].
\]
The search maximized the smallest of these model-specific identification margins,
\[
U(S)=\min_i u_i(S),
\]
using cortical responses predicted for sub-01. Thus, we averaged over competitors within each source model before taking the minimum across source models. Nearly flat RDMs have low signal variance and receive a small attenuation factor, limiting their score even when correlations with other models are low. 

\methodpara{Greedy selection, validation, and refinement}
For each model set, selection began from three random images (random seed 42). During greedy selection, candidate scoring appends the candidate-to-selected distances to the current RDM. At every greedy step, all remaining candidates were scored; candidates were processed in chunks of 2{,}500 to limit memory use, and the highest-scoring valid candidate was added. Selection continued until $T=100$ images had been chosen. Candidates that failed download, naturalness, or resolution checks were skipped in score order. Accepted candidates were downloaded from the original LAION URL, decoded as RGB, required to have longer image dimension $\geq1000$\,px and natural-image class probability $P(\mathrm{natural})\geq0.85$ according to the classifier described by \citet{roth2025sample}, and saved as square center-cropped PNGs. Candidate features were computed with each model's standard preprocessing, which for SigLIP resized the full image to a square instead of center-cropping it; for the selected images, SigLIP's predicted-response RDMs for these inputs and for the presented crops correlated at $r=.90$--$.92$. With the presented crops, the selection objective of the selected images was marginally lower for the All-Models and High-performance sets (0.6\% and 1.9\%). During refinement, the same score is recomputed after temporarily removing one selected image. After greedy selection, up to 10 refinement passes replaced an image whenever the best valid substitute improved the objective, for a maximum of 10 replacements.

\methodpara{Visual screening replacements}
We manually screened all images to be safe for work. One image in the High performance set (position 1) and one image in the Training-Dataset set did not meet this criterion and were replaced. For each replacement, the flagged image was removed and blacklisted, the remaining 99 images were held fixed, and candidate scoring was rerun on the same candidate pool to choose the best valid substitute, analogous to a single refinement step. 

\subsection*{In silico model recovery}
\methodpara{Simulation design}
To test whether the controversial image sets make it easier to identify the model that generated a given set of responses, we ran two complementary simulations (Fig.~\ref{fig:insilico_unique}a). The first asks how much better a noisy measurement of the data-generating model's RDM correlates with that model than with its competitors, mirroring the criterion used during stimulus selection. The second is a stricter test that more closely resembles the actual experiment: every candidate model first learns its own mapping to the simulated responses from separate natural images, and we ask whether the data-generating model still comes out on top. Both simulations used 100-image sets and cosine-distance RDMs and were run separately in each of the five participant-specific predicted-response spaces (sub-01, sub-03, sub-05, sub-06, and sub-07). To compare image sets across a range of measurement noise, we scaled the noise by a multiplier $k$ and report results as a function of the relative signal-to-noise ratio $s=1/k$. At the reference level ($k=1$), noise was calibrated such that noisy and noise-free RDMs correlated at 0.46, the same target as used during stimulus selection.

\methodpara{Correlation advantage of the data-generating model}
For the first simulation (Fig.~\ref{fig:insilico_unique}a, bottom row), we took each model in turn as the source of the simulated data, added Gaussian noise to its RDM, and computed the Pearson correlation of this noisy RDM with the noise-free RDMs of the source model and of all competing models. The correlation margin is the source-model correlation minus the competitor correlation, averaged over competitors, source models, and 100 noise samples. As a baseline, we computed the same margin for 50 random 100-image sets drawn from the corresponding LAION-natural feature pool. The noise-variance calculation is given in Supplementary Section~\ref{sec:recovery_implementation}.

\methodpara{Model recovery with independently fitted candidate models}
The correlation margin compares candidate RDMs with the data directly. In the actual experiment, however, each model is linked to brain responses through an encoding model fitted on independent data. The second simulation (top row) therefore added Gaussian noise to the cortical response patterns predicted by the source model and, for every candidate model, fitted a ridge regression from its features to these noisy responses on 800 natural images, selecting the regularization strength separately for each response target on a further 200 validation images. Neither set contained the images used to evaluate recovery. We then applied the fitted mappings to each controversial set and to 100 random sets of 100 images, and compared the RDM of each candidate's predicted responses with the RDM of the noisy source responses using Spearman correlation. Recovery was deemed successful when the highest-scoring candidate was the source model, resulting in a recovery accuracy of
\[
A=\frac{1}{M}\sum_{i=1}^{M}\mathbf{1}[\hat{m}_i=i],
\]
where $\hat{m}_i$ is the candidate selected when model $i$ generated the data, and the indicator is 1 for a correct identification and 0 otherwise.

For each source model and noise level, the response noise was calibrated on 100 fitting images so that noisy and noise-free RDMs approximately reached the target correlation, and noise was drawn independently for the fitting, validation, and evaluation images. We evaluated 24 noise levels with 20 noise samples each and repeated the full analysis with three independently drawn 1{,}000-image fitting and validation pools. Noise calibration and ridge settings are given in Supplementary Section~\ref{sec:recovery_implementation}.

\methodpara{Summaries across noise levels and participants}
To summarize performance across noise levels in a single number, we computed the area under each correlation-margin and recovery-accuracy curve between relative signal-to-noise ratios of 0.1 and 10, using trapezoidal integration over $\log_{10}s$ and dividing by the interval width of 2, so that the AUC remains on the scale of the original curve. Before integration, curves were averaged within each participant over noise samples, random image subsets, and independent refit repeats. All in silico results are reported as the mean and SEM across the five participant-specific predicted-response spaces, and summaries across the five model comparisons weight each comparison equally. 

\subsection*{Controversial-stimulus fMRI experiment}
\methodpara{Experimental design}
The main data recording for this study consisted of three fMRI scanning sessions (ses-32, ses-33, ses-34) within the same five participants who had previously completed 31 sessions of a continuous image recognition task (see Section~\nameref{subsec:laionfmri}). Data acquisition took place between January and March 2026, approximately 6--8 months after session 31, at the Max Planck Institute of Human Cognitive and Brain Sciences, Leipzig, Germany. The MRI scanner, scanning sequence, individual headcases for head stabilisation, stimulus projection, viewing distance, image recognition task, experiment instructions, and recording procedure of each session were identical to sessions 1 to 30 of LAION-fMRI, except for stimulus sets and repetitions.

\begin{figure}[!htbp]
    \centering
    \mainfigure{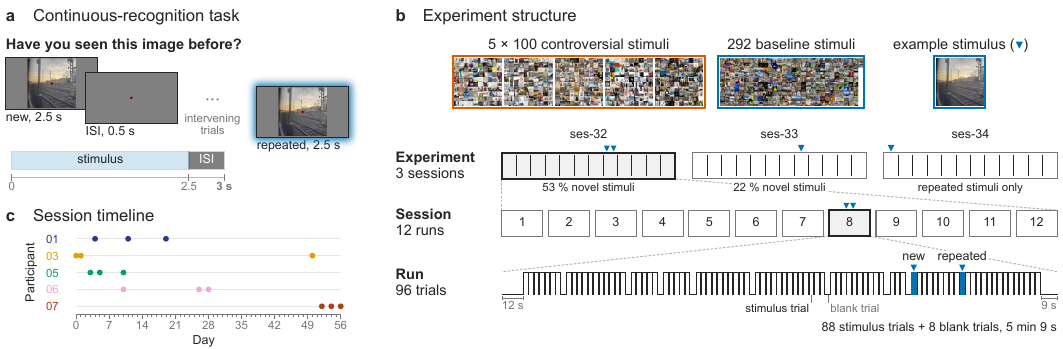}
    \caption{\textbf{Controversial-stimulus fMRI experiment.}
        \textbf{(a)}~Continuous-recognition task. Each stimulus trial showed one image for 2.5\,s on a uniform gray background, followed by a 0.5\,s inter-stimulus interval. A dark red fixation dot remained at the center throughout. Participants indicated by button press whether they had seen the image before. 
        \textbf{(b)}~Experiment structure. The 500 controversial stimuli (orange) and the 292 baseline stimuli (blue) were each presented four times to every participant over three sessions of 12 runs each. Each run contained 96 trials of 3\,s (88 stimulus trials and 8 blank trials), preceded by a 12\,s start period and followed by a 9\,s end period, for a total duration of 5\,min 9\,s. Blue triangles mark the four presentations of an example image appearing twice in run~8 of session~32 (trials 73 and 82), and once in session~33 and session~34. Across participants, new images made up 52.6\,--\,53.9\% of stimulus trials in session~32 and 21.1\,--\,22.4\% in session~33, while session~34 contained repeated images only.
        \textbf{(c)}~Session timeline. Each dot represents one scanning session, plotted on the day it was acquired and counted from the first session (day~0 marks the first acquisition over all participants and sessions). For each participant, the three dots correspond to sessions 32, 33 and 34 from left to right.
        }
    \label{fig:experiment_design}
\end{figure}

Each participant viewed the same 792 images, 500 controversial images consisting of five 100-image sets (Fig.~\ref{fig:stimulus_grids}) curated from LAION-natural and 292 baseline images (Fig.~\ref{fig:stimulus_grids_vicco292}). To ensure that the baseline images are independent of the training data of any model, volunteers provided them from their personal smartphones and cameras together with newly acquired photographs by the authors. These images have neither been available online (i.e., they cannot be part of LAION-natural) nor have they been shown in any of the previous 31 sessions. Image content ranges from natural objects to scenes including people, animals, food, tools, landscapes, and scenes of everyday life, including atypical perspectives or unusual object arrangements. Every image was presented four times, spread pseudo-randomly over the three sessions, with at least one within-session repeat and one repeat occurring in a separate session. Each session consisted of 12 runs of 96 trials, with 88 image trials and 8 blank trials per run, making a total of 1{,}056 image presentations and 96 blank trials per session (Fig.~\ref{fig:experiment_design}b).

As in LAION-fMRI, participants performed a continuous recognition task, pressing one of two buttons with their right index finger to indicate whether the image was new (top button) or had appeared in an earlier trial or session (lower button).  Each trial lasted 3\,s: images were shown for 2.5\,s and followed by a 0.5\,s inter-stimulus interval (Fig.~\ref{fig:experiment_design}a), with responses during the inter-stimulus interval being assigned to the preceding image. Blank trials had the same duration of 2.5\,s without showing an image. The first 12\,s and the last 9\,s of each run held no trial. A small red fixation dot remained visible throughout the entire run.

\methodpara{Repetition schedule}
Each image was scheduled for four presentations. Stimulus allocation and presentation order were generated separately for each participant before data collection, such that each image appeared two or three times within one session and at least once in another, leading to possible repetition schedules of 3\,+\,1, 2\,+\,2, or 2\,+\,1\,+\,1 (without fixed order). As a result, the first session contained mostly novel images, the second contained novel and repeated images, and the third contained only repeated images. The 100-image set of the All Models condition was not part of session 32 but instead presented only in sessions 33 and 34, whereas all other images were spread over all three sessions. Within each session, trial orders were reshuffled until no image appeared in consecutive trials, and blank trials were placed pseudo-randomly at approximately even intervals to provide baseline periods and temporal jitter.

Nearly all images had four single-trial response estimates, with 13 exceptions. First, 12 images of sub-06 have only three estimates because one planned presentation of each image was unavailable in each of the 12 runs of session 34. Second, one image of sub-03 appears to have six estimates, because it had to be replaced after two presentations due to sensitive content. The new image kept the same name and was shown four times in session 34. Consequently, runs 01 and 12 of session 34 have 89 image trials and 7 blank trials each (instead of 88 and 8). All available estimates were retained.

\methodpara{Stimulus presentation}
Stimuli were presented in exactly the same way as during the stimulus-selection sessions 1 to 30.  The experiment was set up in PsychoPy~\citep{peirce2019psychopy} with the Python package exptools2~\citep{exptools2} and ran on a Linux computer. It was shown in full-screen mode at 1{,}920\,$\times$\,1{,}080 pixels and 60\,Hz on a PROPixx MRI/MEG DLP LED projector (VPixx Technologies) which projected onto a rear-projection screen standing at the back of the scanner bore. Participants viewed the projection through a mirror mounted on the head coil. The projector had a linear luminance response and we applied no gamma correction or other color transformation, so pixel values were displayed unchanged. As a result, dark and mid-range colors in the stimulus images appeared brighter than on a standard computer display. With room lights dimmed, the gray background (RGB 128, 128, 128) had a luminance of 225\,cd\,m$^{-2}$ and full white (255, 255, 255) had 446\,cd\,m$^{-2}$ (CIE $x$\,=\,0.379, $y$\,=\,0.338) and appeared warmer (about 3{,}700\,K) than on a standard computer display. Primary RGB colors measured 187\,cd\,m$^{-2}$ ($x$\,=\,0.661, $y$\,=\,0.327) for red (255, 0, 0), 259\,cd\,m$^{-2}$ ($x$\,=\,0.198, $y$\,=\,0.703) for green (0, 255, 0) and 20\,cd\,m$^{-2}$ ($x$\,=\,0.159, $y$\,=\,0.046) for blue (0, 0, 255). All values are means of five readings taken at the screen center with a CS-100 Chroma Meter (Konica Minolta).

Images were displayed at the center of the screen at their native resolution of 1{,}000\,$\times$\,1{,}000 pixels, with one image pixel mapped to one display pixel and no scaling or interpolation. This corresponded to approximately 9.2\,$\times$\,9.2 degrees of visual angle (26.5\,$\times$\,26.5\,cm stimulus projection size) at a viewing distance of 164.8 to 165.7\,cm depending on the participant. The display background was kept at the same uniform gray (128, 128, 128) throughout the session, both during runs and between runs, so that participants were not exposed to abrupt changes in luminance. Before each run, a white message reading ``Waiting for scanner...'' was shown together with the run number. At the first scanner trigger, it was replaced by a dark red fixation dot (139, 0, 0), which stayed at the center of the screen until the end of the run. Each run began with 12\,s and ended with 9\,s of fixation only. After the final fixation period, the participant's accuracy in the recognition task for that run was displayed as feedback to keep participants engaged and attentive. The feedback remained on the screen until the experimenter ended the run.

\methodpara{Session procedure}
All sessions followed the same procedure. Before each session, participants completed a short questionnaire on sleep duration and quality, food intake, stress level, and anything unusual about their physical or mental state on that day. After each session, a second questionnaire asked about discomfort, sleepiness, concentration, and anything unusual during scanning. We used the questionnaires to keep the participants' state similar across sessions, to note irregularities, and to keep awareness about how to achieve good scanning performance. They were not analysed. Before scanning, the lower part of an individual headcase was placed in the head coil and (with eyes closed) the participant was aligned with the positioning laser of the scanner so that the inner corners of the eyes lay on markings on the upper part of the head case. The upper part of the head case was used only for this alignment and then removed to avoid pressure on the head during the long scanning session. A pulse oximeter was clipped to the left ring finger and a pressure pad taped to the left side below the ribcage. All participants wore earplugs and foam padding covered their ears. For sub-01 and sub-07, a small additional piece of foam was placed between the head and the headcase. Participants were then moved to the isocenter of the scanner. They stayed in the scanner for the whole session. After every run (or fieldmap if it followed a run), the experimenter asked via intercom if everything was fine. Participants had been told to answer only if they needed a break or if something was wrong, to keep the head movement to a minimum. If there was no answer, the experimenter started the next run after about 15\,s. Including preparation time, consecutive runs with no fieldmap in between were about 1\,min apart (session medians 59 to 83\,s, measured from the last volume of one run to the first volume of the next). Each session took 89 to 96\,min from the head scout to the last field map. The 12 functional runs took 77 to 84\,min from the first volume of run~01 to the last volume of run~12. For each participant, acquisition started at about the same time of day in all sessions, within a range of $\pm$45\,min.

\methodpara{MRI acquisition}
Imaging parameters were identical to the stimulus-selection sessions 1 to 30. All data were acquired on a 7\,T MAGNETOM Terra.X (Siemens Healthineers, software version XA60) with an 8-channel transmit and 32-channel receive head coil (Nova Medical). Each session began with a 3D head scout, based on which the automatic alignment of the scanner (AutoAlign, Siemens Healthineers) reproduced the slice positions of the participant's session~1. This was followed by a structural image, a first fieldmap and 12 functional runs in three blocks of four. Further fieldmaps were acquired after runs 4, 8 and 12.

Functional data were acquired with a multiband gradient-echo echo-planar imaging sequence of the University of Minnesota (release R017)~\cite{moeller2010} using three echoes with echo times (TE) of 11.0, 28.8 and 46.6\,ms, repetition time (TR) 1.9\,s, flip angle 60$^{\circ}$, 72 axial slices, field of view 160\,$\times$\,196\,mm, matrix 90\,$\times$\,110, voxel size 1.78\,$\times$\,1.78\,$\times$\,1.8\,mm, multiband factor 3, in-plane GRAPPA factor 3, partial Fourier 6/8, echo spacing 0.59\,ms, bandwidth 2{,}058\,Hz per pixel, anterior-to-posterior phase encoding and fat saturation. Each run consisted of 163 volumes (5\,min 9\,s) and was preceded by a single-band reference image. Magnitude and phase images were saved for each echo. Field maps were acquired with a dual-echo gradient-echo sequence (TE 5.00 and 6.02\,ms, TR 672\,ms, flip angle 50$^{\circ}$) with the same slice positions and voxel size as the functional runs. The structural image was a 3D gradient-echo scan oriented like the functional slices (five echoes with TE 4.00, 8.51, 13.02, 17.53 and 22.04\,ms, TR 27\,ms, flip angle 12$^{\circ}$, voxel size 0.89\,$\times$\,0.89\,$\times$\,0.9\,mm, GRAPPA factor 2 in both phase-encoding directions).

Cardiac and respiratory signals were recorded in all sessions with a pulse oximeter and a pressure pad at 2{,}000\,Hz (MP150 with AcqKnowledge~4, BIOPAC Systems). The physiological data were not used in any analysis reported here.

\methodpara{Preprocessing and single-trial response estimation}
 As for LAION-fMRI, analyses used the second echo (TE = 28.82\,ms). We first corrected slice timing and, in the same interpolation step, upsampled the time series from the acquired TR of 1.9\,s to the 1.0\,s stimulus-onset grid used by GLMsingle. We then estimated corrections for gradient nonlinearities, fieldmap-based susceptibility distortions, and head motion, aligned runs within and across sessions, and registered the functional data to each participant's structural image using FSL and ANTs \citep{jenkinson2012fsl,avants2011ants}. To limit interpolation, all spatial transforms were combined and applied to each slice-time-corrected volume in a single resampling step, yielding a final voxel size of 1.778\,mm isotropic. The correction sequence and software settings are described in Supplementary Section~\ref{sec:preprocessing_implementation}. Single-trial response estimates were then obtained with GLMsingle, using the same TYPED beta estimates as for LAION-fMRI \citep{prince2022glmsingle}. Betas were z-scored within each session separately for each voxel across all trials, after which blank trials were discarded; analyses requiring one response pattern per image averaged all available presentations.

\subsection*{Independent model evaluation}
\methodpara{Evaluation encoding models}
To evaluate models independently of stimulus selection, we fitted a separate set of evaluation encoding models for each participant. Whereas the selection encoding models were trained on sub-01's responses to the 1{,}492 shared LAION-fMRI images, the evaluation encoding models were trained on each participant's 4{,}712 participant-specific images, and the shared images were reserved for choosing the feature layer. The controversial and same-session baseline images were not included in either encoder fitting or layer selection.

For each candidate layer, we flattened the layer output and mapped it to 5{,}920 dimensions with sparse random projection (SRP; scikit-learn default density, with a seed derived from the model and layer identifiers), which gave all layers a common dimensionality and kept fitting tractable \citep{conwell2024well}. Features were standardized using training-set means and standard deviations, and training responses were standardized separately for each voxel. We then fitted ridge regressions with an intercept, choosing the regularization strength separately for each voxel from 20 logarithmically spaced values between 0.1 and $10^7$. To reduce dependence on a particular split of the training data, we selected the penalty by analytical leave-one-out cross-validation within the training half of each of five random 50/50 splits (NumPy seed 42) and used the median of the five selected values for the final fit on all 4{,}712 images.

\methodpara{Layer selection}
Because the layer that best predicts brain responses can differ between models and participants, we selected the evaluation layer separately for each participant and model, choosing the layer whose predicted responses best matched the measured responses to the shared layer-selection images under mixed RSA (defined below). To match the size of the test sets, alignment was averaged over 1{,}000 random subsets of 100 layer-selection images (seeds 0--999).

\subsection*{Model--brain alignment metrics}
\methodpara{Fixed and mixed RSA}
Both RSA variants compare a model RDM with the RDM of measured brain responses. For evaluation, RDMs contained correlation distances, that is, one minus the Pearson correlation between two image-response patterns across feature or voxel coordinates, and we used their upper-triangular entries, excluding the diagonal, as a vector $\mathbf{d}$ of image-pair dissimilarities. Unless otherwise noted, measured and predicted responses were restricted to the high-level visual ROI before RDM construction. In fixed RSA, the model RDM was computed directly from the unweighted features of the selected layer, without sparse random projection; in mixed RSA, it was computed from the responses predicted by the evaluation encoding model at that layer. Using the layer selected by mixed RSA for both metrics ensured that they evaluated the same model representation. In both cases, alignment was the Spearman correlation between the model and brain RDM vectors,
\[
a=\rho_{\mathrm{S}}(\mathbf{d}_{\mathrm{model}},\mathbf{d}_{\mathrm{brain}}).
\]

\methodpara{Same-session baseline scores}
To compare the 292-image baseline pool with the 100-image controversial sets at equal set size, we drew 1{,}000 random subsets of 100 baseline images for each participant (without replacement within each subset) and averaged each model's fixed and mixed RSA scores across these subsets.

\methodpara{Within-participant noise ceilings}
To relate alignment to how reliably the brain geometry could be measured, we estimated noise ceilings separately for each participant and stimulus set; the within-participant ceiling served as the default scale in the main text. We assigned the repetitions of each image alternately to two splits, averaged the responses within each split, and computed split-half reliability $r_{\mathrm{split}}$ as the Spearman correlation between the two resulting brain RDMs. The Spearman--Brown correction then gave the reliability expected when all repetitions are averaged, and its square root gave the ceiling,
\[
c=\sqrt{\max\!\left\{\frac{2r_{\mathrm{split}}}{1+r_{\mathrm{split}}},0\right\}}.
\]
For the baseline, the ceiling was averaged over the same 1{,}000 subsets used for RSA scoring.

\methodpara{Between-participant noise ceilings}
As an alternative scale, we computed between-participant ceilings from the participant-level brain RDMs \citep{nili2014toolbox,kriegeskorte2008rsa}. For each participant, the lower bound was the correlation of that participant's RDM with the mean RDM of the remaining participants, and the upper bound was its correlation with the mean RDM of all participants; the reported ceiling is the average of the two bounds. For the baseline, this estimate was averaged over 200 subsets of 100 images.

\subsection*{Primary quantitative summaries}
\methodpara{Statistical units and intervals}
Unless stated otherwise, participants were the independent units of analysis: model scores, simulation repeats, random image subsets, and repeated analysis splits were averaged within participant before uncertainty was estimated. Model-family comparisons instead used models or matched model pairs as units, as described below. Confidence intervals for mean differences and model-specific retention percentages were two-sided 95\% Student's $t$ intervals, computed on the within-participant condition differences for paired comparisons. These intervals assume independent participants and approximately normally distributed participant-level estimates, and were computed on the raw or noise-ceiling-normalized scores without Fisher transformation. The one exception is the normalized alignment decrease in Fig.~\ref{fig:image_controls}d, for which we used a percentile participant-bootstrap interval. Captions define the intervals for each analysis, and Supplementary Tables~\ref{tab:results_participant_statistics}--\ref{tab:results_image_property_statistics} report detailed estimates as well as descriptive regional and image-property summaries.

\methodpara{Mean alignment}
For each RSA metric and model set, we summarized alignment in each condition by averaging the scores of the same models within each participant, and defined the alignment decrease as the baseline mean minus the controversial-image mean. For noise-ceiling-normalized analyses, we divided each controversial-image score by the participant's ceiling for that stimulus set and each baseline score by the participant's mean baseline ceiling before computing the same difference. Group summaries are means across participants.

\methodpara{Model-score spread}
To quantify how strongly a stimulus set separates models, we measured the spread of their scores as the median absolute difference across all pairs of models,
\[
G=\operatorname*{median}_{m<m'}|a_m-a_{m'}|,
\]
where $a_m$ is the alignment score of model $m$ in that condition, computed separately for each participant, model set, and RSA metric. For the baseline, we computed the spread within each of the 1{,}000 subsets and then averaged, so that it estimates the spread expected within a single random 100-image set. The spread ratio, a descriptive summary, is the mean controversial-image spread across participants divided by the mean baseline spread.

\subsection*{Image properties and matched-control analyses}
\methodpara{Image embedding map}
To show where the controversial and baseline images lie relative to natural reference images, we embedded all stimulus pools with CLIP-L2B and projected them into two dimensions with a single t-SNE fit after standardization and PCA \citep{vandermaaten2008tsne}. Figure~\ref{fig:image_controls}a shows the 1{,}121 non-OOD images of the 1{,}492-image layer-selection set as a gray reference density.

\methodpara{Low-level image properties}
We quantified 13 image statistics covering luminance, contrast, color, spatial frequency, edges, symmetry, entropy, and compression; the full list is given in Supplementary Section~\ref{sec:ood_implementation}. Figure~\ref{fig:image_controls}b displays five of them (luminance, RMS contrast, colorfulness, mean edge magnitude, and high/low spatial-frequency energy ratio), standardized jointly across the baseline and five controversial pools; the matching analysis below used all 13.

\methodpara{Stimulus typicality}
To test whether the controversial images were atypical for the models, we measured how probable each image was under a reference distribution of the encoding-training images, both in model-feature space and in the space of predicted brain responses. For each participant and model, we fitted a probabilistic PCA (PPCA) density \citep{tipping1999ppca} to the 4{,}712 encoding-training images, using either the model features, standardized with the encoding model's training mean and scale, or the responses predicted by the encoding model within the high-level visual ROI. Lower log likelihood indicates a less typical image, and evaluation images did not contribute to the reference distribution. We z-scored each log likelihood against the training images (mean and population standard deviation) and, for Fig.~\ref{fig:image_controls}b, averaged these z scores for each image across the 105 participant--model combinations, so that they remain in training-reference units. PPCA settings are given in Supplementary Section~\ref{sec:ood_implementation}.

\methodpara{Matched natural-image controls}
We next asked whether alignment remained lower for controversial images once these image differences were controlled for (Fig.~\ref{fig:image_controls}c). To obtain natural control images that the encoding models had not been trained on, we split each participant's 4{,}712 participant-specific images ten times at random into 3{,}770 training and 942 held-out images. In each split, we refitted the encoding models on the training fold, standardizing features within the fold and using a single ridge penalty for all voxels, namely the median of the penalties selected for high-level visual voxels in the original encoding model. Shared-image responses did not enter this analysis.

We then evaluated mixed RSA on the 100 controversial images, on a random 100-image held-out control, and on four held-out controls matched to the controversial images in different spaces: (i) all 13 basic image properties; (ii) feature-space and (iii) prediction-space typicality, each given by a one-dimensional PPCA log likelihood with the reference distribution fitted on the training fold only; and (iv) model features, represented by the first 20 principal components of the selected-layer features, with the PCA fitted after standardizing the combined controversial and held-out feature matrices. Within each space, we standardized the coordinates against the held-out pool and assigned one unique held-out image to each controversial image, minimizing the total Euclidean distance across all 100 pairs. Matching was performed separately for each participant, model, model set, and split. Alignment scores were averaged across splits and models within each model set and then equally across the five model sets within participant. The distributions shown next to the alignment scores, which indicate how closely each control matched the controversial images, are described in Supplementary Section~\ref{sec:matching_implementation}.

\subsection*{Generalization across models and model-group comparisons}
\methodpara{93-model evaluation set}
The evaluation set comprised 93 models after excluding the 25 Taskonomy checkpoints from the 118-model collection (Supplementary Table~\ref{tab:full_conwell_roster}). Every model was evaluated in all five participants on both controversial and baseline images, following the evaluation procedure of \citet{conwell2024well}. Main-text alignment summaries used noise-ceiling-normalized scores, averaged across models within each participant and then across participants. Baseline scores were first averaged over ten random 100-image subsets for each model. The 95\% confidence interval for the mean decrease was a Student $t$ interval over the five paired participant differences. Normalized scores were not Fisher-transformed. For Supplementary Fig.~\ref{fig:large_benchmark_gap}, participant-averaged raw model scores were divided by the participant-mean condition-specific correlation ceiling. Spread was calculated from raw scores within each of 1{,}000 size-matched baseline draws before averaging.

\methodpara{Baseline-to-controversial model relationship}
To test whether models with higher baseline alignment also retained higher alignment on controversial images (Fig.~\ref{fig:model_comparisons}b), we averaged each model's noise-ceiling-normalized alignment across the five participants and computed Spearman's rank correlation between baseline and controversial-image alignment across the 93 model means. This analysis is descriptive, because related checkpoints can share architectures or training procedures and baseline alignment is itself measured with error.

\methodpara{Inductive-bias model groups}
We asked whether controversial images changed the alignment differences between model groups defined by architecture, training objective, or training data, the three axes examined by \citet{conwell2024well} (Fig.~\ref{fig:model_comparisons}a). These comparisons used groups assembled for each contrast, including models beyond the 93-model evaluation set; Supplementary Table~\ref{tab:inductive_bias_roster} lists all models, group assignments, and matched pairs. The architecture comparison included 37 convolutional networks and 22 transformers; because training objective and training data were not held constant across these models, this comparison is observational. The training-objective comparison included ten self-supervised ResNet-50 models trained on ImageNet, four non-contrastive and six contrastive. The training-data comparison included 21 architecture-matched pairs, each consisting of one model trained on ImageNet-1K and one trained on ImageNet-21K or ImageNet-22K.

\methodpara{Held-out LAION-fMRI comparison set}
As the reference condition for these comparisons, we used images from LAION-fMRI. To keep them independent of layer selection, we split the 1{,}492 shared images into two halves: for this analysis only, layers were selected on the 746 even-indexed images, and the 746 odd-indexed images were held out for evaluation. Each model used this layer and the same encoding procedure for both its held-out LAION-fMRI score and its score on the All-Models controversial set, so that the two scores were obtained with the same models and image-set size. From the held-out half, we drew 1{,}000 subsets of 100 images, using the same subsets for every model and participant, and averaged each model's mixed RSA score across them before averaging across the five participants.

\methodpara{Inductive-bias statistical tests}
For each axis, the primary outcome was the change in the group difference from held-out LAION-fMRI images to controversial images; we also tested the group difference within each image set. All tests used raw alignment scores and treated models, or matched pairs, as the independent units, with participants and image subsets averaged beforehand. For architecture and training objective, we used two-sided pooled $t$-tests; for the change outcome, we first computed each model's controversial-minus-LAION-fMRI score and compared it between groups. For training data, we used two-sided paired $t$-tests across the 21 matched pairs, and the change test compared the paired training-data effect between image sets. Confidence intervals are two-sided 95\% $t$ intervals, and we applied the Benjamini--Hochberg false-discovery-rate correction across the three axes, separately for each of the three outcomes. These tests assume approximately normal model-level scores or pair differences and, for pooled tests, equal group variances. Treating checkpoints as independent is an approximation, because related checkpoints can share architectures, code bases, initializations, or training procedures. Because the stimuli and checkpoints were fixed, the inference is conditional on the evaluated image pools. For display in Fig.~\ref{fig:model_comparisons}a, scores were divided by each participant's condition-specific within-participant noise ceiling before averaging; held-out LAION-fMRI ceilings were averaged over the same 1{,}000 subsets as the scores, and controversial-image ceilings were those of the primary analysis.

\subsection*{Use of generative AI tools}
Generative AI tools (Claude Code, Anthropic; Codex, OpenAI) were used to assist with code development and language editing. All outputs were reviewed and validated by the authors, who take full responsibility for the content.

\section*{Data Availability}
The fMRI responses and the images presented in the scanner are part of LAION-fMRI \citep{zerbe2026laionfmri} and will be made publicly available upon publication at \url{https://laion-fmri.hebartlab.com/}. The candidate images of the stimulus selection were drawn from LAION-natural \citep{roth2025sample}, available at \url{https://huggingface.co/datasets/andropar/relaion2b-natural}. The Natural Scenes Dataset \citep{allen2022nsd} is available at \url{http://naturalscenesdataset.org}. The selected image sets, the records of the stimulus selection, and the source data of all figures and statistics will be made publicly available upon publication at \url{https://doi.org/10.5281/zenodo.24684265}.

\section*{Code Availability}
The code for the stimulus selection, the encoding models, and all analyses will be made publicly available upon publication at \url{https://github.com/andropar/controversial_natural_stimuli} and archived at \url{https://doi.org/10.5281/zenodo.24684265}.

\section*{Funding}
This work was supported by a research group grant by the Max Planck Society awarded to M.N.H., co-funded by the European Union (ERC Starting Grant project COREDIM ERC-StG-2021-101039712 to M.N.H.), a LOEWE Start Professorship to M.N.H. (Hessian Ministry of Higher Education, Science, Research, and the Arts), the Deutsche Forschungsgemeinschaft (German Research Foundation, DFG) under Germany’s Excellence Strategy (EXC 3066/1 “The Adaptive Mind”, Project No. 533717223), and the Israel Science Foundation (grant no. 534/24). H.H.S. is supported by the Luxembourg National Research Fund (FNR) under the CORE project BayesCompare. 

\section*{Ethics}
The study was approved by the Ethics Committee of the Medical Faculty of Leipzig University (reference number 127/22-ek) and conducted in accordance with the Declaration of Helsinki. All participants provided written informed consent prior to participation and received monetary compensation for their time.

\section*{Author Contributions}
J.R., M.N.H. and T.G. conceived and designed the study. J.R., H.H.S., C.C., N.K., M.N.H. and T.G. discussed the methodology. J.R. developed the stimulus-selection framework, assembled the model set and extracted the model features. J.Z. collected the fMRI data and the baseline photographs, and J.Z. and J.R. preprocessed the fMRI data. J.R. performed the analyses, created the figures and wrote the first draft of the manuscript. M.N.H. and T.G. supervised the work, and M.N.H. acquired funding. All authors reviewed and edited the manuscript.

\section*{Competing Interests}
The authors declare no competing interests.

\section*{Additional Information}
Supplementary Information is available for this paper. Correspondence and requests for materials should be addressed to J.R., M.N.H., or T.G.

\clearpage
\renewcommand{\thefigure}{S\arabic{figure}}
\renewcommand{\thetable}{S\arabic{table}}
\setcounter{figure}{0}
\setcounter{table}{0}

\section{Supplements}\label{sec:supplements}

\subsection{Supplementary figures}

\begin{figure}[H]
    \centering
    \includegraphics[width=\linewidth]{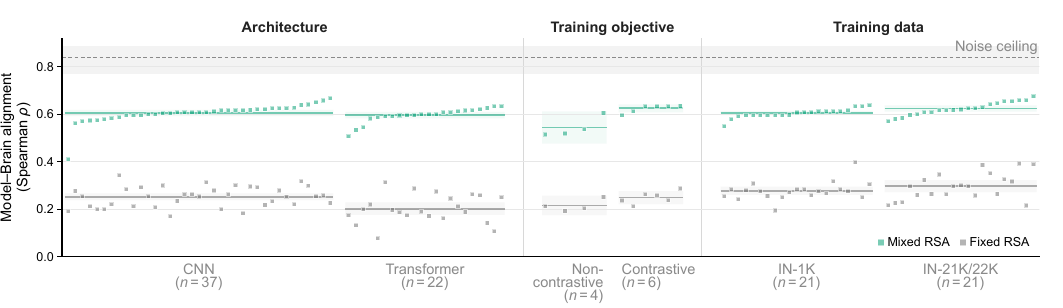}
    \caption{\textbf{Fixed and mixed RSA alignment on held-out LAION-fMRI images.} To compare the two RSA variants on conventional natural images, we evaluated the 110 checkpoints of the architecture, training-objective, and training-data comparisons in Fig.~\ref{fig:model_comparisons}a on the 746 odd-indexed shared LAION-fMRI images, after selecting layers separately for each participant and model on the 746 even-indexed shared images. Each participant's score was computed from a single RDM over all 746 held-out images. Fixed RSA compared correlation-distance RDMs of sparsely projected model features (5{,}920 dimensions) with the measured high-level visual cortex RDM, whereas mixed RSA used the participant-specific evaluation encoding models; both scored alignment as the Spearman correlation between RDM upper triangles. Mixed RSA alignment (mean $\rho=.606$) exceeded fixed RSA alignment (mean $\rho=.255$) for all 110 checkpoints, but both remained below the noise ceiling (mean $.839$). Small squares show model means across the five participants for mixed RSA (green) and fixed RSA (gray), sorted by mixed RSA alignment within each group. Horizontal lines and pale bands show group means and model-level 95\% confidence intervals. The gray band spans the five within-participant noise ceilings, each the square root of the Spearman--Brown-corrected split-half RDM reliability on the same images, and the dashed line shows their mean. The architecture comparison includes 37 convolutional networks and 22 transformers, the training-objective comparison includes four non-contrastive and six contrastive models, and the training-data comparison includes 21 matched model pairs.}
    \label{fig:laion_fmri_fixed_mixed}
\end{figure}

\begin{figure}[H]
    \centering
    \captionsetup{font=footnotesize,width=\linewidth,skip=4pt}
    \includegraphics[width=\linewidth]{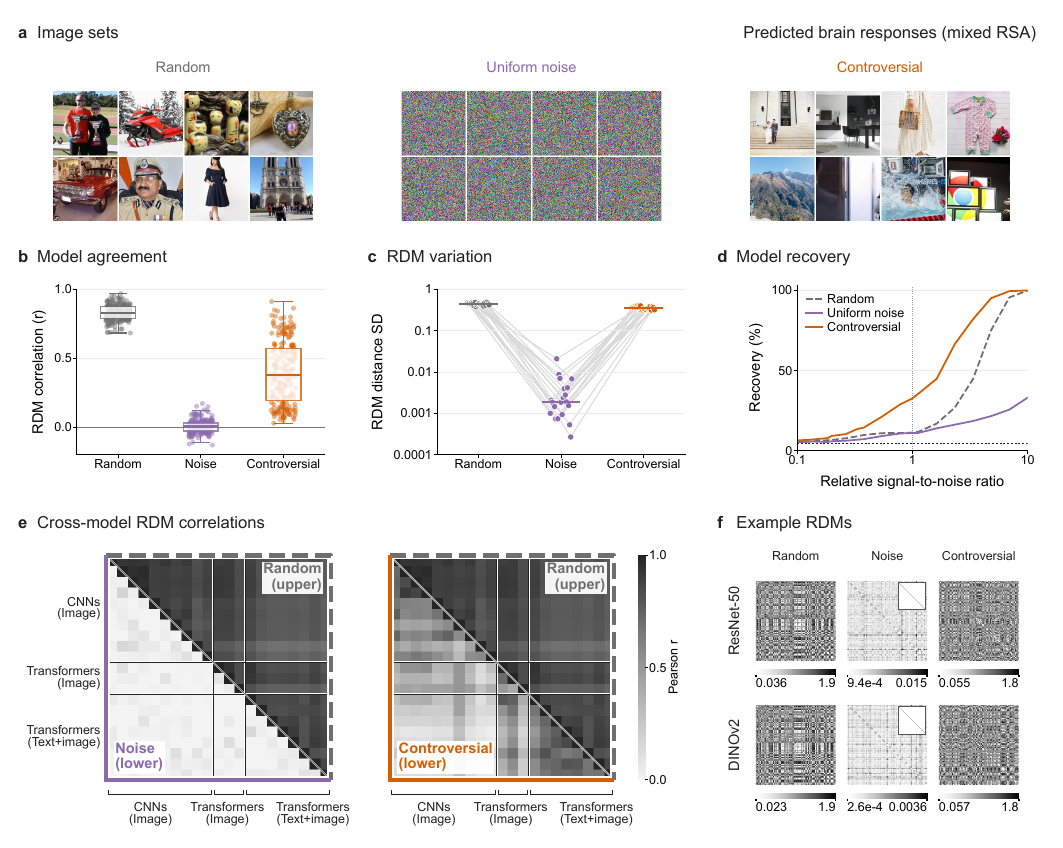}
    \caption{\textbf{Representational geometry and model recovery for random, uniform-noise and controversial images.}
To illustrate why decorrelated model RDMs do not guarantee model recovery, we compared model agreement and RDM variation for the predicted high-level visual cortex responses (mixed RSA) of the 21 All-Models models in five participants. Statistics were computed within each image set, averaged over random sets where applicable, and then averaged equally over participants.
\textbf{(a)} Eight examples per condition. Noise pixels were sampled independently in each RGB channel from a uniform distribution. Controversial images are the 100 All-Models scanner stimuli; the random control comprises 100 disjoint 100-image sets from LAION-natural, excluding readout-fitting and controversial images.
\textbf{(b)} Pearson correlations between cosine-distance model RDMs. Each dot represents one of 210 model pairs; boxes show median and interquartile range. Model pairs are descriptive units, not independent replicates.
\textbf{(c)} Standard deviation of RDM distances on a logarithmic axis. Dots represent models, gray lines connect conditions and horizontal bars show medians.
\textbf{(d)} Model recovery with independently fitted readouts (800 fitting and 200 validation images) and Gaussian response noise added to fitting, validation and evaluation responses. The recovered candidate had the highest Spearman RSA with the noisy source RDM; chance is 4.8\% (dotted line). Relative SNR 1 corresponds to a noise-free--noisy RDM correlation of 0.46.
\textbf{(e)} Mean model-RDM correlations: random above the diagonal, noise or controversial below. Families contain ten image CNNs, three image transformers and eight text-and-image transformers. Negative values appear white on the 0--1 scale.
\textbf{(f)} ResNet-50 and DINOv2 RDMs for sub-01 and the first random set, each on its own scale; noise insets use the random-image scale.}
    \label{fig:noise_stimulus_geometry}
\end{figure}

\begin{figure}[H]
    \centering
    \includegraphics[width=\linewidth]{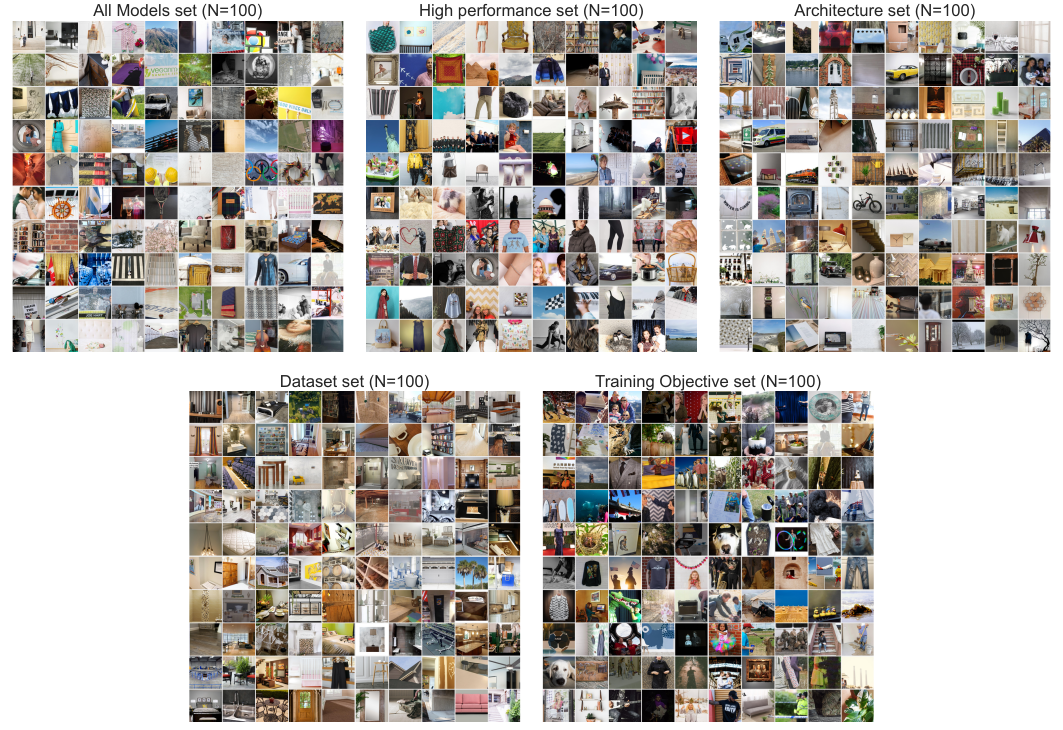}
    \caption{\textbf{Controversial stimuli for all five model sets.}
        All 500 controversial images, depicted in their 100-image sets for All-Models, High performance, Architecture, Training-Dataset, and Training-Objective.}
    \label{fig:stimulus_grids}
\end{figure}

\begin{figure}[H]
    \centering
    \includegraphics[width=\linewidth]{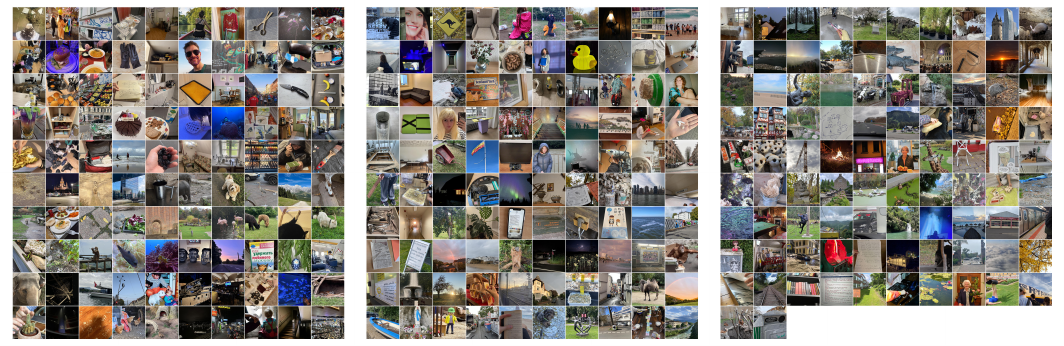}
    \caption{\textbf{Baseline stimuli.}
        All 292 baseline images taken by volunteers and the authors with different devices.}
    \label{fig:stimulus_grids_vicco292}
\end{figure}

\begin{figure}[H]
    \centering
    \includegraphics[width=\linewidth]{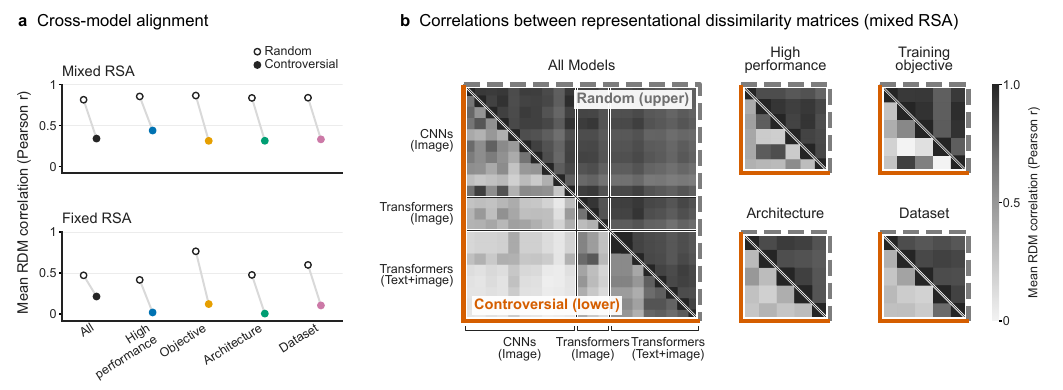}
    \caption{\textbf{Controversial stimuli reduce cross-model representational alignment.} \textbf{(a)} Mean model-RDM Pearson correlation for mixed RSA (top) and fixed RSA (bottom), comparing controversial and size-matched random sets. Mixed RSA uses the predicted responses of the five participant-specific encoding spaces, and error bars show $\pm1$ SEM across these spaces. Fixed RSA uses the models' feature-space geometries directly and therefore has one result and no participant SEM; model pairs are not independent replicates. \textbf{(b)} Mixed-RSA correlations between model RDMs, averaged equally across the same five encoding spaces: random above the diagonal, controversial below. Negative values appear white on the shared 0--1 color scale.}
    \label{fig:model_alignment_detail}
\end{figure}

\begin{figure}[H]
    \centering
    \captionsetup{font=footnotesize,width=\linewidth,skip=4pt}
    \includegraphics[width=0.95\linewidth]{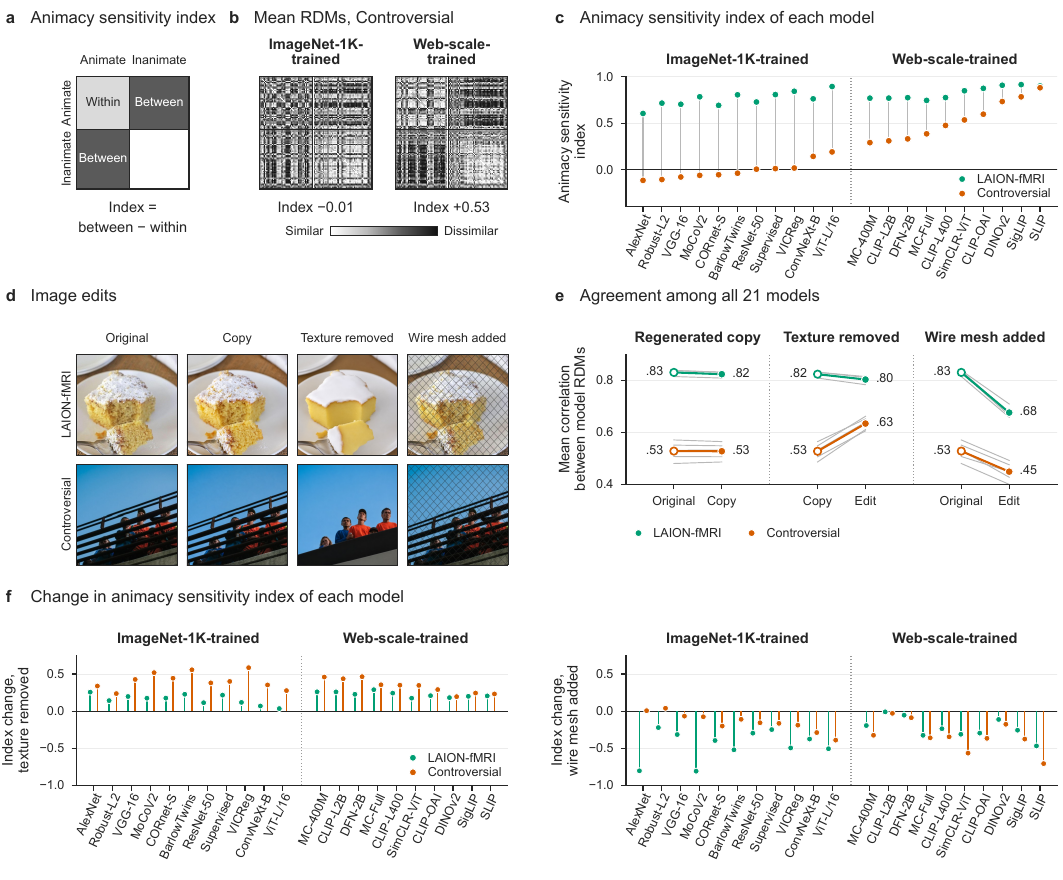}
    \caption{\textbf{Models disagree on animate--inanimate structure in controversial images, and fine texture contributes to this disagreement.}
To quantify what the 21 models of the All-Models set disagree on, we measured how strongly each model's RDM separates animate from inanimate images and tested whether fine image texture changes this separation. All RDMs were computed from the models' predicted responses of high-level visual cortex (mixed RSA) in the participant-specific encoding spaces; no measured brain responses were used. An image counted as animate if the vision--language model GPT 6 Astra rated the visibility of people or animals as 2 or higher on a scale from 0 (absent) to 3 (dominant).
\textbf{(a)} The animacy sensitivity index of an RDM is the mean dissimilarity between animate and inanimate images minus the mean dissimilarity among animate images, computed on z-scored dissimilarities.
\textbf{(b)} Mean RDMs of the 11 ImageNet-1K-trained and the 10 web-scale-trained models for the All-Models controversial images, averaged across participants and shown as ranks, with animate images (47 of 100) sorted before inanimate images.
\textbf{(c)} Animacy sensitivity index of each model for held-out LAION-fMRI images (100 per participant) and for the controversial images. The index was high in all 21 models for LAION-fMRI images (0.60--0.92). For controversial images, it was close to zero in the ImageNet-1K-trained models (mean $-0.01$) but remained positive in the web-scale-trained models (mean $0.53$).
\textbf{(d)} To test whether fine texture causes these differences, we removed and added texture in the 100 controversial images and in 100 LAION-fMRI images. To remove texture, we asked the image generator of GPT 6 Astra to remove fine texture and repeating patterns while keeping people, animals, objects and poses. Because image generation itself alters an image, these images were compared with a regenerated copy, generated without an edit. To add texture, we overlaid the same wire mesh on every original image. Edited images were passed through the unchanged models and encoding models and were not shown in the scanner.
\textbf{(e)} Agreement among the 21 models, measured as the mean Pearson correlation between the RDMs of all 210 model pairs. Regenerated copies preserved the agreement of the originals, and their RDMs correlated with those of the originals at $r=0.97$ (controversial) and $r=0.98$ (LAION-fMRI) on average across models. Removing texture increased agreement for controversial images (0.53 to 0.63) but not for LAION-fMRI images (0.82 to 0.80), and adding the wire mesh decreased agreement in both image sets (0.53 to 0.45 and 0.83 to 0.68). Thin lines show participants and markers show participant means.
\textbf{(f)} Change in each model's animacy sensitivity index after texture removal, relative to the regenerated copy, and after adding the wire mesh, relative to the original. Removing texture increased the index in all 21 models in both image sets. Adding the wire mesh decreased it in all 21 models for LAION-fMRI images and in 19 models for controversial images, for which the index of the ImageNet-1K-trained models was already close to zero. Values in c and f are participant means. Edits of LAION-fMRI images used one participant's images and the encoding models of the four other participants; all other analyses used all five participants.}
    \label{fig:model_disagreement_animacy}
\end{figure}

\begin{figure}[H]
    \centering
    \includegraphics[width=\linewidth]{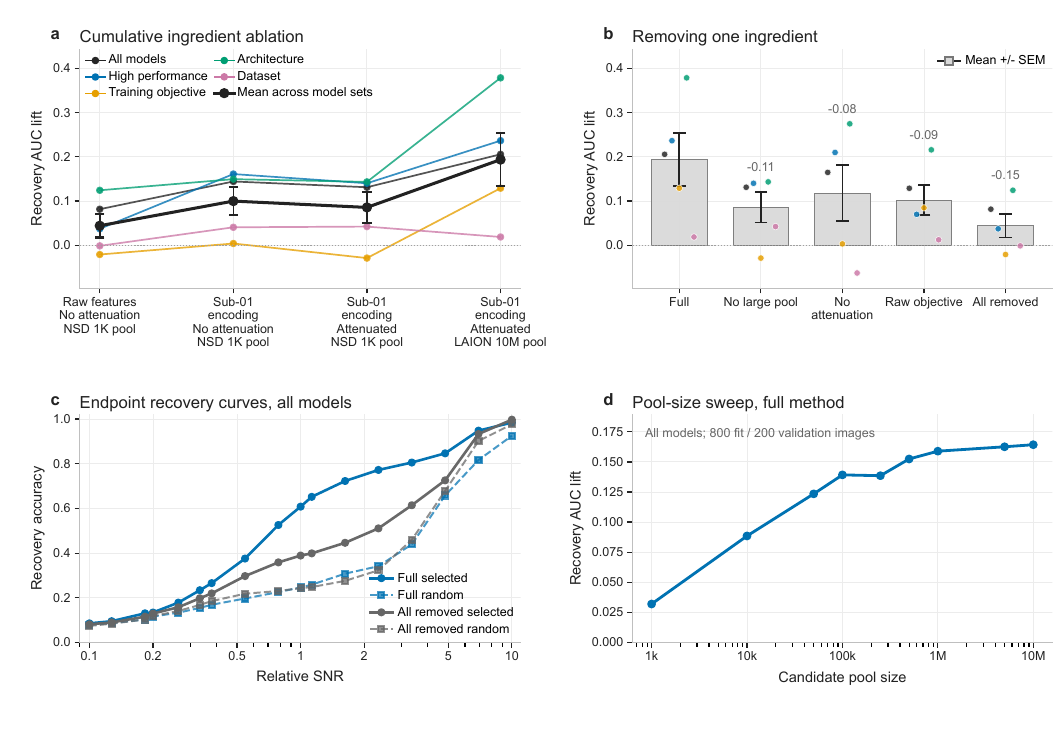}
    \caption{\textbf{Stimulus-selection ablation analysis.}
        The All-Models conditions in this analysis used the 20 models of the four other sets, without AlexNet.
        To determine how much each component of the selection procedure contributed to model recovery, we removed the large candidate pool, selection based on predicted brain responses for sub-01 rather than on raw model features, and the analytical adjustment for measurement noise, alone and in combination. So that all conditions could be compared on an equal footing, the full procedure used a standardized 10-million-image LAION-natural pool, and each condition was compared with five randomly selected image sets. Recovery used independently fitted candidate models (Methods) with readouts fitted on 320 and validated on 80 images, noise-free-to-noisy calibration, 20 noise samples, and three independent refits, and was summarized as the AUC over relative SNRs of 0.1--10. The plotted outcome is the gain in recovery AUC over random selection.
        \textbf{(a)} Sequential addition of selection components, from selection based on model features without adjustment for measurement noise in the NSD shared-1K pool to the full procedure. Colored lines show individual model sets and black summaries show mean $\pm$ SEM across the five model sets.
        \textbf{(b)} Individual component ablations of the full procedure: restricting the candidate pool to NSD shared-1K, removing the adjustment for measurement noise, or selecting images based on model features. The ``all removed'' condition repeats the first condition in a. Colored points show individual model sets; neutral bars and intervals show mean $\pm$ SEM across the five model sets.
        \textbf{(c)} All-Models recovery curves for the full procedure and the condition with all components removed.
        \textbf{(d)} All-Models recovery across LAION-natural candidate-pool sizes for the full procedure, evaluated with 800 fitting and 200 validation images. The 10M reference used a standardized pool; the final selections used the model-specific pool sizes listed in Methods.}
    \label{fig:selection_ablation}
\end{figure}

\begin{figure}[H]
    \centering
    \includegraphics[width=\linewidth]{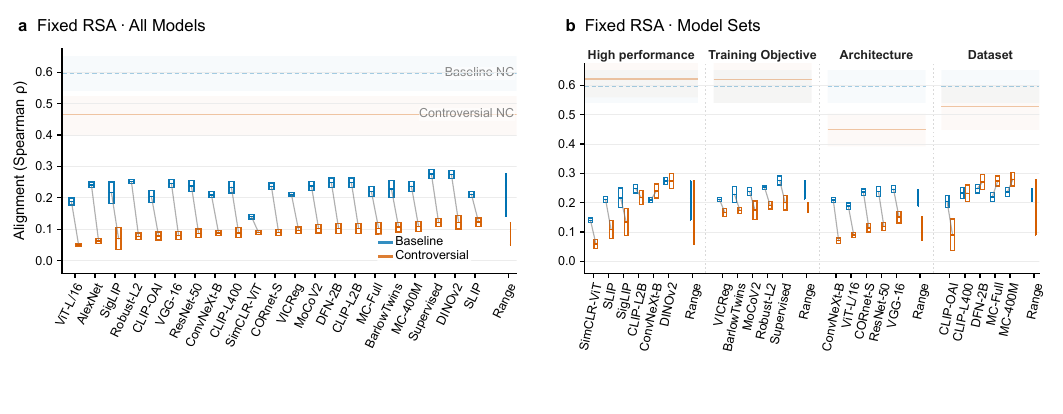}
    \caption{\textbf{Fixed RSA on baseline and controversial scanner images.} Fixed RSA compares unprojected model-feature RDMs directly with the measured brain RDMs, here at the layer selected by mixed RSA on independent shared LAION-fMRI images. \textbf{(a)} All-Models set. \textbf{(b)} Four smaller model sets. Boxes show the mean (line) $\pm$ SEM across the five participants for each model, for same-session baseline (blue) and controversial (orange) images. Gray lines connect the same model across conditions. Range bars mark the minimum, median and maximum of the model means in each condition. Horizontal reference lines and pale bands show mean between-participant noise ceilings and SEMs, using the midpoint of the lower and upper bounds. As for mixed RSA, alignment was lower for controversial than for baseline images, but the change in model-score spread was not consistent across model sets: spread changed by factors of 0.69, 2.21, 0.68, 1.17, and 2.17 for the All-Models, High performance, Training-Objective, Architecture, and Training-Dataset sets, respectively.}
    \label{fig:fixed_rsa_scanner}
\end{figure}

\begin{figure}[H]
    \centering
    \includegraphics[width=\linewidth]{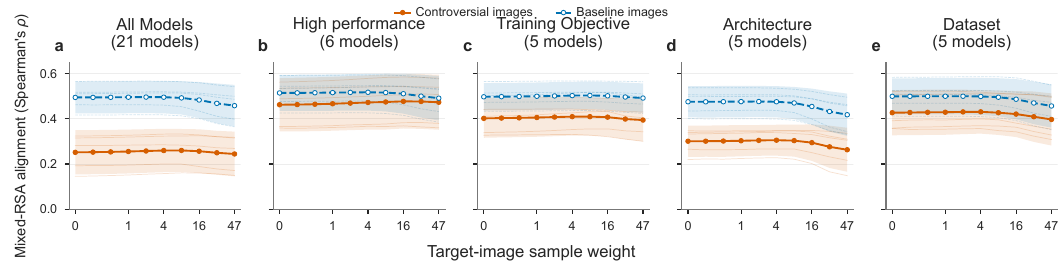}
    \caption{\textbf{Mixed RSA alignment changes little when encoding models are refitted with controversial images.}
        To test whether the alignment decrease arose because the evaluation encoding models were fitted only on LAION-fMRI images, we refitted them with additional responses to the controversial images and gave these images increasing weight relative to the 4{,}712 participant-specific LAION-fMRI training images, each of which had weight one. To keep test images out of fitting, each 100-image controversial set was split into five folds of 80 training and 20 test images, repeated twice, and the test images and the 292 baseline images were excluded from fitting, standardization, and ridge-penalty selection. Alignment was the Spearman correlation between predicted and measured RDMs of 20 test images, and baseline scores averaged 1{,}000 draws of 20 baseline images. Panels show \textbf{(a)} All-Models, \textbf{(b)} High performance, \textbf{(c)} Training-Objective, \textbf{(d)} Architecture, and \textbf{(e)} Training-Dataset. Orange curves show held-out controversial images and blue dashed curves baseline images; weights are spaced ordinally, and at weight 47 the controversial and LAION-fMRI training images had total weights of 3{,}760 and 4{,}712. Thick curves show participant means, shading shows descriptive two-sided 95\% $t$ intervals across the five participants, and faint curves show individual participants.}
    \label{fig:encoding_model_target_weight}
\end{figure}

\begin{figure}[H]
    \centering
    \includegraphics[width=\linewidth]{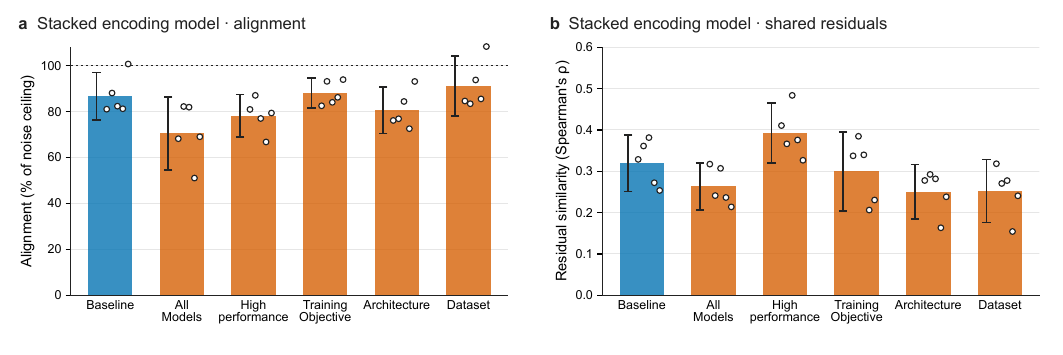}
    \caption{\textbf{A stacked encoding model leaves explainable brain-response structure unexplained.}
        To estimate how much of the explainable brain-RDM structure the evaluated models could jointly account for, we combined the 21 evaluation encoding models of the All-Models set into one stacked encoding model per participant \citep{breiman1996stacked,lin2024stacked}. For each voxel, we first obtained out-of-fold predictions of every encoding model for the 4{,}712 participant-specific LAION-fMRI images (five folds) and then estimated non-negative weights and an intercept by regressing the voxel's response on these 21 predictions. The stacked prediction for the baseline and controversial images applied these weights to the predictions of the 21 encoding models, so that no measured response to these images entered the weights. Alignment was the Spearman correlation between the RDM of the stacked predictions and the measured high-level visual brain RDM (mixed RSA). Dividing this score by the within-participant correlation ceiling gave the normalized alignment $z$, and $1-z^2$ is the fraction of explainable variance left unexplained. Baseline values were averaged over 1{,}000 100-image subsamples of the 292 baseline images within each participant.
        \textbf{(a)} Alignment of the stacked encoding model as a percentage of the correlation ceiling for the baseline and all five controversial sets. The dashed line marks the ceiling. The unexplained fraction of explainable variance was $49\%$ for the All-Models set and $24\%$ for baseline; it was no higher than for baseline for the Training-Objective ($22\%$) and Training-Dataset ($16\%$) sets.
        \textbf{(b)} Leave-one-participant-out residual similarity tests whether the unexplained structure is shared across participants. Within each participant, we regressed the brain-RDM ranks on the ranks of the stacked model's predicted RDM and kept the residuals; residual similarity is the Spearman correlation between each participant's residuals and the mean z-scored residuals of the other participants. In both panels, bars are participant means, intervals are two-sided 95\% $t$ intervals across the five participants, and circles are individual participants.}
    \label{fig:model_space_residuals}
\end{figure}

\begin{figure}[H]
    \centering
    \includegraphics[width=\linewidth]{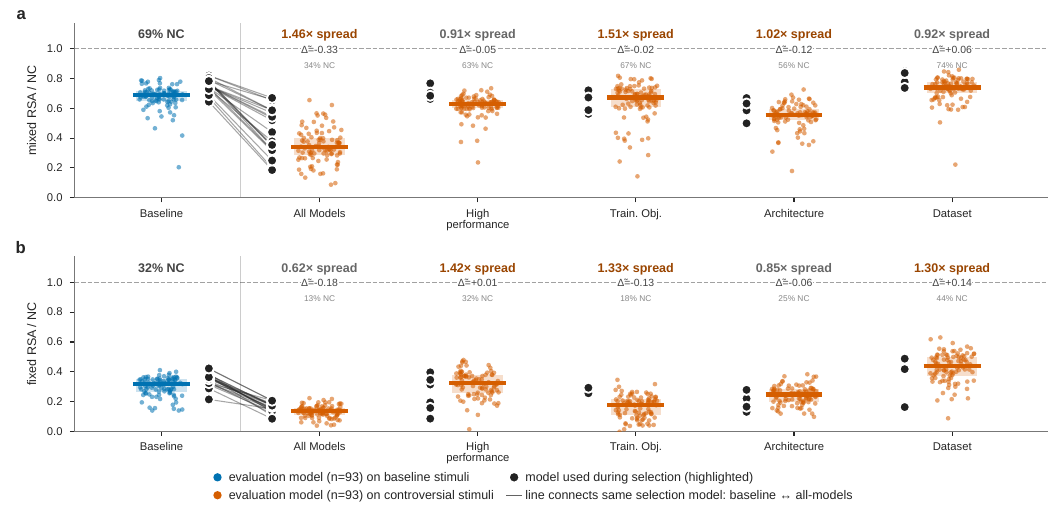}
    \caption{\textbf{Alignment decrease generalizes across the 93-model evaluation set, whereas spread changes vary.}
        Model--brain alignment was evaluated for 93 models from the collection of \citet{conwell2024well} (Supplementary Table~\ref{tab:full_conwell_roster}), excluding the 25 Taskonomy checkpoints, in all five participants and using layers selected with independent LAION-fMRI data. \textbf{(a)} Mixed RSA. \textbf{(b)} Fixed RSA. Blue and orange jittered points show participant-mean raw scores for individual evaluation models on baseline and controversial stimuli divided by the participant-mean condition-specific correlation ceiling; shaded boxes show the interquartile range and horizontal lines show the median. Larger black points show scores for the smaller model set used to select each controversial stimulus set. Gray lines connect the same selection model between baseline and the All-Models controversial set. Annotations report the evaluation-set median as a percentage of the noise ceiling, the paired median controversial-minus-baseline change in normalized scores, and the raw-score spread ratio. For this ratio, spread was calculated separately inside each of 1{,}000 size-100 baseline draws and then averaged within participant.}
    \label{fig:large_benchmark_gap}
\end{figure}

\begin{figure}[H]
    \centering
    \includegraphics[width=\linewidth]{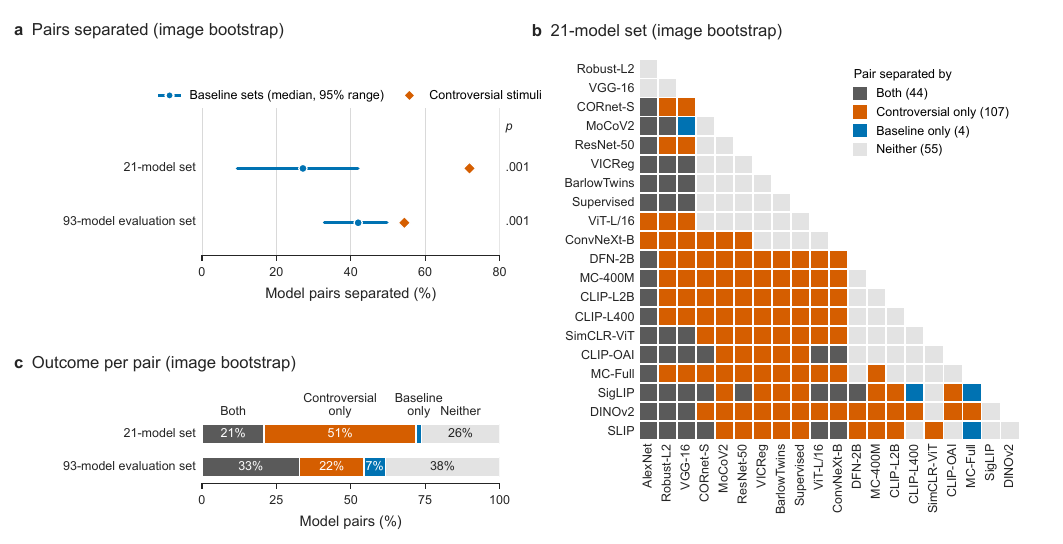}
    \caption{\textbf{Controversial stimuli separate more model pairs than size-matched baseline image sets.}
To test whether controversial stimuli reveal differences between models that baseline images leave unresolved, we counted the model pairs whose mixed RSA alignment differed reliably on the 100 All-Models controversial images and on each of 1{,}000 random 100-image subsets of the 292-image same-session baseline pool, using the same participants, encoding models, and layers. Alignment was the Spearman correlation between predicted and measured RDMs, Fisher $z$ transformed and averaged across participants without noise-ceiling normalization. Each pair was tested with an image bootstrap, in which the participant-mean difference was divided by its standard deviation across 1{,}000 bootstrap resamples of the images and compared with a standard normal distribution, and counted as separated when its $p$ value remained significant after Benjamini--Hochberg correction across all pairs of that image set ($q<.05$).
\textbf{(a)} Percentage of model pairs separated for the 21-model set (210 pairs) and the 93-model evaluation set (4{,}278 pairs). Blue points and lines show the median and central 95\% range across baseline subsets; orange diamonds show the controversial set. The $p$ column gives the one-sided rank probability, with the plus-one correction, that a baseline subset separates at least as many pairs as the controversial set. Controversial stimuli separated 71.9\% of pairs in the 21-model set, compared with a baseline median of 27.1\%, and 54.4\% in the 93-model evaluation set, compared with 42.0\%. Because the baseline subsets overlap, their spread underestimates that of independent image sets; after a finite-population correction, the probabilities were .001 and .002, respectively.
\textbf{(b)} Outcome for each of the 210 model pairs of the 21-model set. A pair counts as separated by baseline images when at least half of the baseline subsets separate it. Models are ordered by mean alignment on controversial images.
\textbf{(c)} The same outcomes as percentages of all pairs for both model sets. In the 21-model set, controversial stimuli separated 107 pairs that a typical baseline subset did not, whereas baseline subsets separated 4 pairs that controversial stimuli did not. In the 93-model evaluation set, these shares were 22\% and 7\% of pairs, so controversial stimuli changed which pairs were separated rather than only adding pairs. For fixed RSA on the 93-model evaluation set, by contrast, controversial images separated fewer pairs than baseline subsets (1.6\% versus a median of 23.5\%).}
    \label{fig:model_pair_separation}
\end{figure}

\clearpage
\subsection{Supplementary tables}\label{sec:supplementary_tables}

\begin{table}[H]
\centering
\footnotesize
\setlength{\tabcolsep}{4pt}
\renewcommand{\arraystretch}{1.05}
\resizebox{\linewidth}{!}{%
\begin{tabular}{l c l l l l c}
\toprule
\textbf{Model} & \textbf{Set} & \textbf{Architecture} & \textbf{Training data} & \textbf{Training objective} & \textbf{Layer} & \textbf{Pool} \\
\midrule
\multicolumn{7}{l}{\textit{Architecture set} --- fixed objective and dataset (supervised, ImageNet-1K), varying architecture} \\
VGG-16          & A    & VGG-16        & ImageNet-1K   & supervised cls.\        & \texttt{classifier.5}                  & flat \\
ResNet-50       & A    & ResNet-50     & ImageNet-1K   & supervised cls.\        & \texttt{flatten}                       & flat \\
ConvNeXt-B      & A, S & ConvNeXt-Base & ImageNet-1K   & supervised cls.\        & \texttt{features.5.23.block.2}         & GAP  \\
ViT-L/16        & A    & ViT-L/16      & ImageNet-1K   & supervised cls.\        & \texttt{encoder\_layer\_19.add}        & CLS  \\
CORnet-S        & A    & CORnet-S      & ImageNet-1K   & supervised cls.\        & \texttt{decoder.flatten}               & flat \\
\addlinespace
\multicolumn{7}{l}{\textit{Training-Objective set} --- fixed architecture (ResNet-50) and dataset (ImageNet-1K), varying objective} \\
Supervised      & T    & ResNet-50     & ImageNet-1K   & supervised cls.\        & \texttt{flatten}                       & flat \\
BarlowTwins     & T    & ResNet-50     & ImageNet-1K   & SSL: Barlow Twins       & \texttt{flatten}                       & flat \\
MoCoV2          & T    & ResNet-50     & ImageNet-1K   & SSL: MoCo v2            & \texttt{flatten}                       & flat \\
VICReg          & T    & ResNet-50     & ImageNet-1K   & SSL: VICReg             & \texttt{flatten}                       & flat \\
Robust-L2       & T    & ResNet-50     & ImageNet-1K   & adv.\ robust ($\ell_2$, $\varepsilon{=}3$) & \texttt{model.avgpool}    & flat \\
\addlinespace
\multicolumn{7}{l}{\textit{Training-Dataset set} --- fixed architecture (ViT-L/14) and CLIP image--text objective, varying dataset} \\
MetaCLIP-400M   & D    & ViT-L/14      & MetaCLIP-400M               & CLIP image--text          & \texttt{ln\_post}                & CLS \\
MetaCLIP-Full   & D    & ViT-L/14      & MetaCLIP-FullCC ($\sim$2.5B) & CLIP image--text         & \texttt{ln\_post}                & CLS \\
DFN-2B          & D    & ViT-L/14      & DFN-2B                       & CLIP image--text         & \texttt{blocks.18.attn.qkv}      & CLS \\
CLIP-OpenAI     & D    & ViT-L/14      & WIT-400M (OpenAI)            & CLIP image--text         & \texttt{fc\_norm}                & CLS \\
CLIP-L400M      & D    & ViT-L/14      & LAION-400M                   & CLIP image--text         & \texttt{ln\_post}                & CLS \\
\addlinespace
\multicolumn{7}{l}{\textit{High performance set} --- six high-performing contemporary vision models} \\
SLIP            & S    & ViT-L/16      & YFCC-15M     & SLIP (CLIP $+$ SimCLR)  & \texttt{fc\_norm}                       & CLS \\
SimCLR-ViT      & S    & ViT-L/16      & YFCC-15M     & SSL: SimCLR             & \texttt{fc\_norm}                       & CLS \\
CLIP-L2B        & S    & ViT-L/14      & LAION-2B     & CLIP image--text        & \texttt{blocks.18.attn.qkv}             & CLS \\
DINOv2          & S    & ViT-L/14      & LVD-142M     & SSL: DINOv2             & \texttt{blocks.19.norm2}                & CLS \\
SigLIP          & S    & ViT-SO400M/14 & WebLI        & SigLIP image--text      & \texttt{trunk.fc\_norm}                 & CLS \\
\addlinespace
\multicolumn{7}{l}{\textit{All-Models set only}} \\
AlexNet         & M    & AlexNet       & ImageNet-1K   & supervised cls.\        & \texttt{classifier.5}                  & flat \\
\bottomrule
\end{tabular}
}
\caption{\textbf{Model sets and feature specifications used for stimulus selection.} The four model sets contain 20 distinct models. Set membership: \textbf{A} = Architecture, \textbf{T} = Training-Objective, \textbf{D} = Training-Dataset, \textbf{S} = High performance, \textbf{M} = All-Models only. \emph{Pool} denotes aggregation of the layer output: \emph{flat}, flattened pooled layer output; \emph{GAP}, global average pooling; \emph{CLS}, class-token extraction. The listed layers were used only for stimulus selection; for alignment evaluation, layers were selected independently on the shared LAION-fMRI images (Methods), and fixed RSA used the unprojected model features at the layer selected for mixed RSA. During stimulus selection and the in silico analyses, Robust-L2 inputs were normalized twice, by the feature-extraction transform and again by the model's input layer. For the model--brain comparison we used the correct transformation instead. Evaluating Robust-L2 with doubly normalized inputs left the model–brain results essentially unchanged (All-Models alignment decrease .226 versus .226; spread ratio 3.28 versus 3.13). The in silico analyses thus evaluated the stimuli with the same models that selected them, whereas all model--brain evaluations used singly normalized inputs. The Architecture set comprises VGG-16, ResNet-50, ConvNeXt-B, ViT-L/16, and CORnet-S \citep{simonyan2015very,he2016deep,liu2022convnet,dosovitskiy2021image,kubilius2019brainlike}; the Training-Objective set the supervised ResNet-50 and checkpoints trained with Barlow Twins, MoCo v2, VICReg, or adversarial robustness \citep{zbontar2021barlow,chen2020mocov2,bardes2022vicreg,salman2020robusttransfer}; the Training-Dataset set MetaCLIP, DFN, OpenAI CLIP, and OpenCLIP checkpoints \citep{xu2024metaclip,fang2024dfn,radford2021clip,cherti2023openclip}; and the High performance set the SLIP release and its SimCLR control, an OpenCLIP LAION-2B checkpoint, DINOv2, and SigLIP \citep{mu2022slip,cherti2023openclip,oquab2024dinov2,zhai2023siglip}; the All-Models set adds AlexNet \citep{krizhevsky2012imagenet}.}
\label{tab:model_roster}
\end{table}

\begingroup
\footnotesize
\setlength{\tabcolsep}{3pt}
\renewcommand{\arraystretch}{1.1}
\begin{longtable}{@{}p{0.48\linewidth}p{0.17\linewidth}p{0.23\linewidth}p{0.05\linewidth}@{}}
\caption{\textbf{Participant-level estimates and uncertainty.} Intervals are two-sided 95\% Student $t$ intervals across five participants. Decreases are baseline minus controversial; recovery gains and unexplained-variance changes are controversial minus baseline. Control differences are control minus controversial. Retention is a percentage of noise-ceiling-normalized baseline alignment. pp denotes percentage points. Models and repeated quantities are averaged within participant; the five model comparisons receive equal weight for cross-comparison summaries. These summaries use fixed model and stimulus pools.}\label{tab:results_participant_statistics}\\
\toprule
Comparison & Estimate & 95\% CI & $n$ \\
\midrule
\endfirsthead
\toprule
Comparison & Estimate & 95\% CI & $n$ \\
\midrule
\endhead
\midrule
\multicolumn{4}{r}{Continued on next page}\\
\endfoot
\bottomrule
\endlastfoot
\multicolumn{4}{l}{\textbf{Recovery accuracy}}\\
Across five comparisons & 24.1 pp & 22.7--25.5 & 5 \\
All Models & 22.6 pp & 19.7--25.5 & 5 \\
High performance & 24.4 pp & 21.1--27.8 & 5 \\
Training Objective & 14.7 pp & 11.1--18.3 & 5 \\
Architecture & 45.3 pp & 37.1--53.5 & 5 \\
Training Dataset & 13.6 pp & 10.7--16.5 & 5 \\
\multicolumn{4}{l}{\textbf{Model-to-model alignment}}\\
Mixed RSA & 0.494 & 0.464--0.524 & 5 \\
\multicolumn{4}{l}{\textbf{Mixed RSA alignment decrease}}\\
All Models & 0.230 & 0.198--0.261 & 5 \\
High performance & 0.032 & -0.032--0.095 & 5 \\
Training Objective & 0.050 & 0.029--0.070 & 5 \\
Architecture & 0.152 & 0.098--0.205 & 5 \\
Training Dataset & 0.058 & -0.073--0.188 & 5 \\
\multicolumn{4}{l}{\textbf{Normalized alignment decrease}}\\
118-model evaluation set & 0.295 & 0.215--0.374 & 5 \\
\multicolumn{4}{l}{\textbf{Baseline alignment retained}}\\
DINOv2 & 82.9\% & 66.6--99.2 & 5 \\
SLIP & 80.8\% & 67.7--93.9 & 5 \\
SigLIP & 79.1\% & 61.6--96.6 & 5 \\
Robust-L2 & 31.7\% & 24.8--38.6 & 5 \\
AlexNet & 30.0\% & 24.6--35.4 & 5 \\
\multicolumn{4}{l}{\textbf{Unexplained variance, stacked encoding model}}\\
All Models minus baseline & 24.7 pp & -2.3--51.8 & 5 \\
\multicolumn{4}{l}{\textbf{Control alignment minus controversial}}\\
Held-out & 0.253 & 0.225--0.281 & 5 \\
Low-level & 0.265 & 0.221--0.308 & 5 \\
Feature OOD & 0.241 & 0.218--0.264 & 5 \\
Prediction OOD & 0.252 & 0.225--0.278 & 5 \\
Embedding PCs & 0.276 & 0.249--0.304 & 5 \\
\multicolumn{4}{l}{\textbf{Noise-ceiling decrease}}\\
All Models & 0.064 & 0.037--0.091 & 5 \\
High performance & -0.039 & -0.093--0.014 & 5 \\
Training Objective & -0.031 & -0.066--0.004 & 5 \\
Architecture & 0.111 & 0.042--0.181 & 5 \\
Training Dataset & 0.097 & -0.008--0.203 & 5 \\
\end{longtable}
\endgroup

\begingroup
\footnotesize
\setlength{\tabcolsep}{3pt}
\renewcommand{\arraystretch}{1.1}
\begin{longtable}{@{}p{0.25\linewidth}p{0.12\linewidth}p{0.18\linewidth}p{0.18\linewidth}p{0.2\linewidth}@{}}
\caption{\textbf{Descriptive regional summaries for the 21-model All-Models set.} To test whether the effects were specific to high-level visual cortex, we fitted voxel-specific encoding models for the All-Models networks across visual cortex; the same encoding models underlie the maps in Fig.~\ref{fig:brain_alignment}c,d. To keep selection independent of the scanner data, layers and ridge penalties were selected separately for each voxel on NORDIC-processed, tedana-combined LAION-fMRI responses, with layers selected on the 1{,}492 shared images, and encoder weights were then refitted to the echo-2 responses for the 4{,}712 participant-specific images, so that controversial and baseline images were held out from all fitting and selection. Summaries are restricted to voxels with an independently estimated NCSNR $>0.2$ in four non-overlapping broad masks (early visual cortex (EVC) and dorsal, lateral, and ventral visual cortex) from the participant-specific LAION-fMRI ROI release \citep{zerbe2026laionfmri}. Encoding accuracy is the Pearson correlation between predicted and measured responses across images, averaged across models at each voxel and then across the voxels of each ROI. Regional mixed RSA is the Spearman correlation between predicted and measured correlation-distance RDMs across the voxels of each ROI, averaged across models. Spread is the median absolute pairwise model-score difference, computed at each voxel (encoding) or ROI (RSA) before averaging. The 100 All-Models controversial images were compared with 100 subsets of 100 same-session baseline images, and baseline summaries were calculated within each subset before averaging. Values are participant means $\pm$ SEM across five participants; change is controversial minus baseline. These are descriptive summaries, not regional or voxelwise significance tests.}\label{tab:results_regional_statistics}\\
\toprule
Metric & Region & Baseline & Controversial & Change \\
\midrule
\endfirsthead
\toprule
Metric & Region & Baseline & Controversial & Change \\
\midrule
\endhead
\midrule
\multicolumn{5}{r}{Continued on next page}\\
\endfoot
\bottomrule
\endlastfoot
Mean encoding accuracy & EVC & 0.1990 $\pm$ 0.0347 & 0.2123 $\pm$ 0.0377 & 0.01338 $\pm$ 0.00369 \\
Mean encoding accuracy & Dorsal & 0.1550 $\pm$ 0.0214 & 0.1300 $\pm$ 0.0228 & -0.02502 $\pm$ 0.00488 \\
Mean encoding accuracy & Lateral & 0.1855 $\pm$ 0.0312 & 0.1573 $\pm$ 0.0288 & -0.02820 $\pm$ 0.00501 \\
Mean encoding accuracy & Ventral & 0.1571 $\pm$ 0.0255 & 0.1242 $\pm$ 0.0246 & -0.03292 $\pm$ 0.00482 \\
Encoding-score spread & EVC & 0.0568 $\pm$ 0.0024 & 0.0569 $\pm$ 0.0027 & 0.00006 $\pm$ 0.00036 \\
Encoding-score spread & Dorsal & 0.0606 $\pm$ 0.0024 & 0.0699 $\pm$ 0.0015 & 0.00927 $\pm$ 0.00107 \\
Encoding-score spread & Lateral & 0.0609 $\pm$ 0.0022 & 0.0710 $\pm$ 0.0012 & 0.01010 $\pm$ 0.00143 \\
Encoding-score spread & Ventral & 0.0611 $\pm$ 0.0025 & 0.0695 $\pm$ 0.0017 & 0.00844 $\pm$ 0.00108 \\
Mean regional mixed RSA & EVC & 0.3538 $\pm$ 0.0497 & 0.3383 $\pm$ 0.0553 & -0.01551 $\pm$ 0.01148 \\
Mean regional mixed RSA & Dorsal & 0.2872 $\pm$ 0.0218 & 0.2008 $\pm$ 0.0245 & -0.08637 $\pm$ 0.01641 \\
Mean regional mixed RSA & Lateral & 0.3753 $\pm$ 0.0379 & 0.2580 $\pm$ 0.0388 & -0.11735 $\pm$ 0.01377 \\
Mean regional mixed RSA & Ventral & 0.4059 $\pm$ 0.0412 & 0.2174 $\pm$ 0.0353 & -0.18852 $\pm$ 0.02043 \\
Regional mixed-RSA spread & EVC & 0.0238 $\pm$ 0.0022 & 0.0210 $\pm$ 0.0023 & -0.00273 $\pm$ 0.00288 \\
Regional mixed-RSA spread & Dorsal & 0.0152 $\pm$ 0.0016 & 0.0344 $\pm$ 0.0070 & 0.01916 $\pm$ 0.00635 \\
Regional mixed-RSA spread & Lateral & 0.0303 $\pm$ 0.0040 & 0.0906 $\pm$ 0.0128 & 0.06037 $\pm$ 0.01000 \\
Regional mixed-RSA spread & Ventral & 0.0248 $\pm$ 0.0021 & 0.0621 $\pm$ 0.0115 & 0.03731 $\pm$ 0.00965 \\
\end{longtable}
\endgroup

\begingroup
\footnotesize
\setlength{\tabcolsep}{3pt}
\renewcommand{\arraystretch}{1.1}
\begin{longtable}{@{}p{0.18\linewidth}p{0.24\linewidth}p{0.11\linewidth}p{0.19\linewidth}p{0.12\linewidth}p{0.1\linewidth}@{}}
\caption{\textbf{Model-family contrasts.} Differences are transformer minus CNN, contrastive minus non-contrastive, and ImageNet-21K/22K minus ImageNet-1K, respectively. Change outcomes are the controversial-image contrast minus the held-out LAION-fMRI contrast. Intervals are two-sided 95\% model-level $t$ intervals (architecture and objective) or matched-pair $t$ intervals (training data). $t$ statistics, with degrees of freedom in parentheses, are from two-sided pooled-variance $t$-tests (architecture and objective) or two-sided paired $t$-tests (training data). $p$ values are Benjamini--Hochberg adjusted across the three axes separately for each outcome; intervals and $t$ statistics are not adjusted. Analysis units are 59 models, 10 models, and 21 matched pairs, respectively.}\label{tab:results_model_family_statistics}\\
\toprule
Comparison & Outcome & Difference & 95\% CI & $t$ (df) & Adjusted $p$ \\
\midrule
\endfirsthead
\toprule
Comparison & Outcome & Difference & 95\% CI & $t$ (df) & Adjusted $p$ \\
\midrule
\endhead
\midrule
\multicolumn{6}{r}{Continued on next page}\\
\endfoot
\bottomrule
\endlastfoot
Architecture & Held-out LAION-fMRI & -0.009 & -0.029--0.011 & -0.90 (57) & 0.371 \\
Architecture & Controversial & 0.028 & 0.001--0.054 & 2.08 (57) & 0.042 \\
Architecture & Change between sets & 0.037 & 0.013--0.061 & 3.08 (57) & 0.007 \\
Training objective & Held-out LAION-fMRI & 0.082 & 0.038--0.125 & 4.33 (8) & 0.008 \\
Training objective & Controversial & 0.061 & 0.023--0.098 & 3.76 (8) & 0.008 \\
Training objective & Change between sets & -0.021 & -0.039 to -0.003 & -2.66 (8) & 0.029 \\
Training data & Held-out LAION-fMRI & 0.019 & 0.005--0.033 & 2.87 (20) & 0.014 \\
Training data & Controversial & 0.043 & 0.024--0.061 & 4.81 (20) & $3.2\times10^{-4}$ \\
Training data & Change between sets & 0.023 & 0.008--0.039 & 3.16 (20) & 0.007 \\
\end{longtable}
\endgroup

\begingroup
\footnotesize
\setlength{\tabcolsep}{3pt}
\renewcommand{\arraystretch}{1.1}
\begin{longtable}{@{}p{0.43\linewidth}p{0.16\linewidth}p{0.18\linewidth}p{0.16\linewidth}@{}}
\caption{\textbf{Descriptive image-property differences on the Figure~\ref{fig:image_controls} display scales.} The baseline pool has 292 images and the controversial pool has 500 set memberships (100 in each of five sets). The five basic properties are standardized jointly across these pools using the population standard deviation. Log likelihoods retain encoding-training-reference $z$ scores and are first averaged across participant--model combinations for each image. Change is controversial minus baseline. Repeated image memberships are retained. These fixed-pool summaries have no participant-based confidence intervals.}\label{tab:results_image_property_statistics}\\
\toprule
Property & Baseline & Controversial & Change \\
\midrule
\endfirsthead
\toprule
Property & Baseline & Controversial & Change \\
\midrule
\endhead
\midrule
\multicolumn{4}{r}{Continued on next page}\\
\endfoot
\bottomrule
\endlastfoot
Luminance & -0.398 & 0.232 & 0.630 \\
RMS contrast & -0.080 & 0.047 & 0.127 \\
Colorfulness & 0.082 & -0.048 & -0.130 \\
Edge strength & 0.463 & -0.270 & -0.733 \\
Fine-scale detail & 0.651 & -0.380 & -1.031 \\
Feature log likelihood & -2.222 & -2.931 & -0.709 \\
Predicted-response log likelihood & -0.001 & -0.351 & -0.350 \\
\end{longtable}
\endgroup

\begingroup
\tiny
\setlength{\tabcolsep}{3pt}
\renewcommand{\arraystretch}{0.94}
\begin{longtable}{>{\raggedright\arraybackslash}p{0.39\linewidth} >{\raggedright\arraybackslash}p{0.12\linewidth} >{\raggedright\arraybackslash}p{0.21\linewidth} >{\raggedright\arraybackslash}p{0.18\linewidth}}
\caption{\textbf{Full 118-model collection.} The 93-model evaluation set excludes the 25 Taskonomy checkpoints listed here. Every listed model was evaluated for all five participants using participant-specific layers selected with the independent LAION-fMRI data. The same model set was evaluated for every participant. Source names identify the model library or collection.}\label{tab:full_conwell_roster}\\
\toprule
\textbf{Model} & \textbf{Source} & \textbf{Training approach} & \textbf{Training data} \\
\midrule
\endfirsthead
\caption[]{\textbf{Full 118-model collection} (continued).}\\
\toprule
\textbf{Model} & \textbf{Source} & \textbf{Training approach} & \textbf{Training data} \\
\midrule
\endhead
\midrule
\multicolumn{4}{r}{\emph{continued on next page}}\\
\endfoot
\bottomrule
\endlastfoot
\seqsplit{alexnet\_gn\_ipcl\_imagenet} & ipcl & IPCL & ImageNet-1K \\
\seqsplit{alexnet\_gn\_ipcl\_openimages} & ipcl & IPCL & OpenImages \\
\seqsplit{alexnet\_gn\_ipcl\_places256} & ipcl & IPCL & Places256 \\
\seqsplit{alexnet\_gn\_ipcl\_vggface2} & ipcl & IPCL & VGGFace2 \\
\seqsplit{ViT-B-CLIP} & slip & SimCLR / CLIP / SLIP & YFCC15M \\
\seqsplit{ViT-B-SimCLR} & slip & SimCLR / CLIP / SLIP & YFCC15M \\
\seqsplit{ViT-B-SLIP} & slip & SimCLR / CLIP / SLIP & YFCC15M \\
\seqsplit{ViT-L-CLIP} & slip & SimCLR / CLIP / SLIP & YFCC15M \\
\seqsplit{ViT-L-SimCLR} & slip & SimCLR / CLIP / SLIP & YFCC15M \\
\seqsplit{ViT-L-SLIP} & slip & SimCLR / CLIP / SLIP & YFCC15M \\
\seqsplit{ViT-S-CLIP} & slip & SimCLR / CLIP / SLIP & YFCC15M \\
\seqsplit{ViT-S-SimCLR} & slip & SimCLR / CLIP / SLIP & YFCC15M \\
\seqsplit{ViT-S-SLIP} & slip & SimCLR / CLIP / SLIP & YFCC15M \\
\seqsplit{autoencoding} & taskonomy & Taskonomy task & Taskonomy \\
\seqsplit{class\_object} & taskonomy & Taskonomy task & Taskonomy \\
\seqsplit{class\_scene} & taskonomy & Taskonomy task & Taskonomy \\
\seqsplit{curvature} & taskonomy & Taskonomy task & Taskonomy \\
\seqsplit{denoising} & taskonomy & Taskonomy task & Taskonomy \\
\seqsplit{depth\_euclidean} & taskonomy & Taskonomy task & Taskonomy \\
\seqsplit{depth\_zbuffer} & taskonomy & Taskonomy task & Taskonomy \\
\seqsplit{edge\_occlusion} & taskonomy & Taskonomy task & Taskonomy \\
\seqsplit{edge\_texture} & taskonomy & Taskonomy task & Taskonomy \\
\seqsplit{egomotion} & taskonomy & Taskonomy task & Taskonomy \\
\seqsplit{fixated\_pose} & taskonomy & Taskonomy task & Taskonomy \\
\seqsplit{inpainting} & taskonomy & Taskonomy task & Taskonomy \\
\seqsplit{jigsaw} & taskonomy & Taskonomy task & Taskonomy \\
\seqsplit{keypoints2d} & taskonomy & Taskonomy task & Taskonomy \\
\seqsplit{keypoints3d} & taskonomy & Taskonomy task & Taskonomy \\
\seqsplit{nonfixated\_pose} & taskonomy & Taskonomy task & Taskonomy \\
\seqsplit{normal} & taskonomy & Taskonomy task & Taskonomy \\
\seqsplit{point\_matching} & taskonomy & Taskonomy task & Taskonomy \\
\seqsplit{random\_weights} & taskonomy & Taskonomy task & not specified \\
\seqsplit{reshading} & taskonomy & Taskonomy task & Taskonomy \\
\seqsplit{room\_layout} & taskonomy & Taskonomy task & Taskonomy \\
\seqsplit{segment\_semantic} & taskonomy & Taskonomy task & Taskonomy \\
\seqsplit{segment\_unsup25d} & taskonomy & Taskonomy task & Taskonomy \\
\seqsplit{segment\_unsup2d} & taskonomy & Taskonomy task & Taskonomy \\
\seqsplit{vanishing\_point} & taskonomy & Taskonomy task & Taskonomy \\
\seqsplit{coat\_lite\_tiny} & timm & image classification & ImageNet-1K \\
\seqsplit{convnext\_base} & timm & image classification & ImageNet-1K \\
\seqsplit{convnext\_base\_in22k} & timm & image classification & ImageNet-21K \\
\seqsplit{convnext\_large} & timm & image classification & ImageNet-1K \\
\seqsplit{convnext\_large\_in22k} & timm & image classification & ImageNet-21K \\
\seqsplit{crossvit\_base\_240} & timm & image classification & ImageNet-1K \\
\seqsplit{cspresnet50} & timm & image classification & ImageNet-1K \\
\seqsplit{deit\_base\_patch16\_224} & timm & image classification & ImageNet-1K \\
\seqsplit{dla34} & timm & image classification & ImageNet-1K \\
\seqsplit{eca\_nfnet\_l0} & timm & image classification & ImageNet-1K \\
\seqsplit{efficientnet\_b1} & timm & image classification & ImageNet-1K \\
\seqsplit{efficientnet\_b3} & timm & image classification & ImageNet-1K \\
\seqsplit{ghostnet\_100} & timm & image classification & ImageNet-1K \\
\seqsplit{gmixer\_24\_224} & timm & image classification & ImageNet-1K \\
\seqsplit{gmlp\_s16\_224} & timm & image classification & ImageNet-1K \\
\seqsplit{hardcorenas\_a} & timm & image classification & ImageNet-1K \\
\seqsplit{hardcorenas\_f} & timm & image classification & ImageNet-1K \\
\seqsplit{inception\_v3} & timm & image classification & ImageNet-1K \\
\seqsplit{jx\_nest\_tiny} & timm & image classification & ImageNet-1K \\
\seqsplit{levit\_128} & timm & image classification & ImageNet-1K \\
\seqsplit{mixer\_b16\_224} & timm & image classification & ImageNet-1K \\
\seqsplit{mixer\_b16\_224\_in21k} & timm & image classification & ImageNet-21K \\
\seqsplit{mixer\_l16\_224} & timm & image classification & ImageNet-1K \\
\seqsplit{mixer\_l16\_224\_in21k} & timm & image classification & ImageNet-21K \\
\seqsplit{mobilenetv3\_large\_100} & timm & image classification & ImageNet-1K \\
\seqsplit{nf\_resnet50} & timm & image classification & ImageNet-1K \\
\seqsplit{nfnet\_l0} & timm & image classification & ImageNet-1K \\
\seqsplit{pit\_b\_224} & timm & image classification & ImageNet-1K \\
\seqsplit{pit\_ti\_224} & timm & image classification & ImageNet-1K \\
\seqsplit{poolformer\_s36} & timm & image classification & ImageNet-1K \\
\seqsplit{regnetx\_064} & timm & image classification & ImageNet-1K \\
\seqsplit{regnety\_064} & timm & image classification & ImageNet-1K \\
\seqsplit{resmlp\_big\_24\_224} & timm & image classification & ImageNet-1K \\
\seqsplit{resmlp\_big\_24\_224\_in22ft1k} & timm & image classification & ImageNet-21K \\
\seqsplit{semnasnet\_100} & timm & image classification & ImageNet-1K \\
\seqsplit{seresnext50\_32x4d} & timm & image classification & ImageNet-1K \\
\seqsplit{skresnext50\_32x4d} & timm & image classification & ImageNet-1K \\
\seqsplit{swin\_base\_patch4\_window7\_224} & timm & image classification & ImageNet-1K \\
\seqsplit{swin\_base\_patch4\_window7\_224\_in22k} & timm & image classification & ImageNet-21K \\
\seqsplit{swin\_large\_patch4\_window7\_224} & timm & image classification & ImageNet-1K \\
\seqsplit{swin\_large\_patch4\_window7\_224\_in22k} & timm & image classification & ImageNet-21K \\
\seqsplit{swin\_tiny\_patch4\_window7\_224} & timm & image classification & ImageNet-1K \\
\seqsplit{tnt\_s\_patch16\_224} & timm & image classification & ImageNet-1K \\
\seqsplit{visformer\_small} & timm & image classification & ImageNet-1K \\
\seqsplit{vit\_base\_patch16\_224} & timm & image classification & ImageNet-1K \\
\seqsplit{vit\_base\_patch16\_224\_in21k} & timm & image classification & ImageNet-21K \\
\seqsplit{vit\_base\_patch32\_224} & timm & image classification & ImageNet-1K \\
\seqsplit{vit\_base\_patch32\_224\_in21k} & timm & image classification & ImageNet-21K \\
\seqsplit{vit\_large\_patch16\_224} & timm & image classification & ImageNet-1K \\
\seqsplit{vit\_large\_patch16\_224\_in21k} & timm & image classification & ImageNet-21K \\
\seqsplit{vit\_small\_patch16\_224} & timm & image classification & ImageNet-1K \\
\seqsplit{vit\_small\_patch16\_224\_in21k} & timm & image classification & ImageNet-21K \\
\seqsplit{vit\_small\_patch32\_224} & timm & image classification & ImageNet-1K \\
\seqsplit{vit\_small\_patch32\_224\_in21k} & timm & image classification & ImageNet-21K \\
\seqsplit{vit\_tiny\_patch16\_224} & timm & image classification & ImageNet-1K \\
\seqsplit{xception} & timm & image classification & ImageNet-1K \\
\seqsplit{xcit\_nano\_12\_p16\_224} & timm & image classification & ImageNet-1K \\
\seqsplit{xcit\_nano\_12\_p8\_224} & timm & image classification & ImageNet-1K \\
\seqsplit{alexnet} & torchvision & image classification & ImageNet-1K \\
\seqsplit{densenet121} & torchvision & image classification & ImageNet-1K \\
\seqsplit{googlenet} & torchvision & image classification & ImageNet-1K \\
\seqsplit{mnasnet1\_0} & torchvision & image classification & ImageNet-1K \\
\seqsplit{mobilenet\_v2} & torchvision & image classification & ImageNet-1K \\
\seqsplit{resnet101} & torchvision & image classification & ImageNet-1K \\
\seqsplit{resnet152} & torchvision & image classification & ImageNet-1K \\
\seqsplit{resnet18} & torchvision & image classification & ImageNet-1K \\
\seqsplit{resnet50} & torchvision & image classification & ImageNet-1K \\
\seqsplit{shufflenet\_v2\_x1\_0} & torchvision & image classification & ImageNet-1K \\
\seqsplit{squeezenet1\_0} & torchvision & image classification & ImageNet-1K \\
\seqsplit{vgg16} & torchvision & image classification & ImageNet-1K \\
\seqsplit{ResNet50-BarlowTwins-BS2048} & vissl & self-supervised & ImageNet-1K \\
\seqsplit{ResNet50-ClusterFit-16K-RotNet} & vissl & self-supervised & ImageNet-1K \\
\seqsplit{ResNet50-DeepClusterV2-2x224+6x96} & vissl & self-supervised & ImageNet-1K \\
\seqsplit{ResNet50-JigSaw-Goyal19} & vissl & self-supervised & ImageNet-1K \\
\seqsplit{ResNet50-JigSaw-P100} & vissl & self-supervised & ImageNet-1K \\
\seqsplit{ResNet50-MoCoV2-BS256} & vissl & self-supervised & ImageNet-1K \\
\seqsplit{ResNet50-PIRL} & vissl & self-supervised & ImageNet-1K \\
\seqsplit{ResNet50-RotNet} & vissl & self-supervised & ImageNet-1K \\
\seqsplit{ResNet50-SimCLR} & vissl & self-supervised & ImageNet-1K \\
\seqsplit{ResNet50-SwAV-BS4096-2x224+6x96} & vissl & self-supervised & ImageNet-1K \\
\end{longtable}
\endgroup

\begingroup
\footnotesize
\setlength{\tabcolsep}{4pt}
\renewcommand{\arraystretch}{1.08}
\begin{longtable}{>{\raggedright\arraybackslash}p{0.24\linewidth} >{\raggedright\arraybackslash}p{0.64\linewidth} >{\centering\arraybackslash}p{0.06\linewidth}}
\caption{\textbf{Models used for the inductive-bias comparisons.} Model identifiers match the figure source data. The architecture comparison contains 37 convolutional networks and 22 transformers; the training-objective comparison contains four non-contrastive and six contrastive self-supervised ResNet-50 models trained on ImageNet. The training-data comparison contains 21 pairs: matching pair numbers identify models with the same architecture trained on ImageNet-1K or ImageNet-21K/22K. There are 110 distinct models across these comparisons; a model used in more than one comparison is listed in each. These groups differ from the 118-model evaluation set in Supplementary Table~\ref{tab:full_conwell_roster}.}\label{tab:inductive_bias_roster}\\
\toprule
\textbf{Group} & \textbf{Model identifier} & \textbf{Pair} \\
\midrule
\endfirsthead
\caption[]{\textbf{Models used for the inductive-bias comparisons} (continued).}\\
\toprule
\textbf{Group} & \textbf{Model identifier} & \textbf{Pair} \\
\midrule
\endhead
\midrule
\multicolumn{3}{r}{\emph{continued on next page}}\\
\endfoot
\bottomrule
\endlastfoot
\multicolumn{3}{l}{\textit{Architecture}} \\
Convolutional & \seqsplit{alexnet\_classification} & -- \\
Convolutional & \seqsplit{convnext\_base\_classification} & -- \\
Convolutional & \seqsplit{convnext\_large\_classification} & -- \\
Convolutional & \seqsplit{cspresnet50\_classification} & -- \\
Convolutional & \seqsplit{densenet121\_classification} & -- \\
Convolutional & \seqsplit{dla34\_classification} & -- \\
Convolutional & \seqsplit{eca\_nfnet\_l0\_classification} & -- \\
Convolutional & \seqsplit{efficientnet\_b1\_classification} & -- \\
Convolutional & \seqsplit{efficientnet\_b3\_classification} & -- \\
Convolutional & \seqsplit{ghostnet\_100\_classification} & -- \\
Convolutional & \seqsplit{gmixer\_24\_224\_classification} & -- \\
Convolutional & \seqsplit{gmlp\_s16\_224\_classification} & -- \\
Convolutional & \seqsplit{googlenet\_classification} & -- \\
Convolutional & \seqsplit{hardcorenas\_a\_classification} & -- \\
Convolutional & \seqsplit{hardcorenas\_f\_classification} & -- \\
Convolutional & \seqsplit{inception\_v3\_classification} & -- \\
Convolutional & \seqsplit{mnasnet1\_0\_classification} & -- \\
Convolutional & \seqsplit{mobilenet\_v2\_classification} & -- \\
Convolutional & \seqsplit{mobilenetv3\_large\_100\_classification} & -- \\
Convolutional & \seqsplit{nf\_resnet50\_classification} & -- \\
Convolutional & \seqsplit{nfnet\_l0\_classification} & -- \\
Convolutional & \seqsplit{regnetx\_064\_classification} & -- \\
Convolutional & \seqsplit{regnety\_064\_classification} & -- \\
Convolutional & \seqsplit{resnet101\_classification} & -- \\
Convolutional & \seqsplit{resnet152\_classification} & -- \\
Convolutional & \seqsplit{resnet18\_classification} & -- \\
Convolutional & \seqsplit{resnet50\_classification} & -- \\
Convolutional & \seqsplit{semnasnet\_100\_classification} & -- \\
Convolutional & \seqsplit{seresnext50\_32x4d\_classification} & -- \\
Convolutional & \seqsplit{shufflenet\_v2\_x1\_0\_classification} & -- \\
Convolutional & \seqsplit{skresnext50\_32x4d\_classification} & -- \\
Convolutional & \seqsplit{squeezenet1\_0\_classification} & -- \\
Convolutional & \seqsplit{timm\_\_convnextv2\_tiny\_fcmae\_ft\_in1k} & -- \\
Convolutional & \seqsplit{timm\_\_edgenext\_small\_usi\_in1k} & -- \\
Convolutional & \seqsplit{timm\_\_efficientnetv2\_rw\_s\_ra2\_in1k} & -- \\
Convolutional & \seqsplit{vgg16\_classification} & -- \\
Convolutional & \seqsplit{xception\_classification} & -- \\
Transformer & \seqsplit{coat\_lite\_tiny\_classification} & -- \\
Transformer & \seqsplit{crossvit\_base\_240\_classification} & -- \\
Transformer & \seqsplit{deit\_base\_patch16\_224\_classification} & -- \\
Transformer & \seqsplit{jx\_nest\_tiny\_classification} & -- \\
Transformer & \seqsplit{levit\_128\_classification} & -- \\
Transformer & \seqsplit{pit\_b\_224\_classification} & -- \\
Transformer & \seqsplit{pit\_ti\_224\_classification} & -- \\
Transformer & \seqsplit{poolformer\_s36\_classification} & -- \\
Transformer & \seqsplit{swin\_base\_patch4\_window7\_224\_classification} & -- \\
Transformer & \seqsplit{swin\_large\_patch4\_window7\_224\_classification} & -- \\
Transformer & \seqsplit{swin\_tiny\_patch4\_window7\_224\_classification} & -- \\
Transformer & \seqsplit{timm\_\_beit\_base\_patch16\_224\_in22k\_ft\_in22k\_in1k} & -- \\
Transformer & \seqsplit{timm\_\_deit3\_small\_patch16\_224\_fb\_in1k} & -- \\
Transformer & \seqsplit{timm\_\_swinv2\_tiny\_window8\_256\_ms\_in1k} & -- \\
Transformer & \seqsplit{tnt\_s\_patch16\_224\_classification} & -- \\
Transformer & \seqsplit{visformer\_small\_classification} & -- \\
Transformer & \seqsplit{vit\_base\_patch16\_224\_classification} & -- \\
Transformer & \seqsplit{vit\_base\_patch32\_224\_classification} & -- \\
Transformer & \seqsplit{vit\_large\_patch16\_224\_classification} & -- \\
Transformer & \seqsplit{vit\_small\_patch16\_224\_classification} & -- \\
Transformer & \seqsplit{vit\_small\_patch32\_224\_classification} & -- \\
Transformer & \seqsplit{vit\_tiny\_patch16\_224\_classification} & -- \\
\addlinespace
\multicolumn{3}{l}{\textit{Training objective}} \\
Contrastive & \seqsplit{ResNet50-BarlowTwins-BS2048\_selfsupervised} & -- \\
Contrastive & \seqsplit{ResNet50-DeepClusterV2-2x224+6x96\_selfsupervised} & -- \\
Contrastive & \seqsplit{ResNet50-MoCoV2-BS256\_selfsupervised} & -- \\
Contrastive & \seqsplit{ResNet50-PIRL\_selfsupervised} & -- \\
Contrastive & \seqsplit{ResNet50-SimCLR\_selfsupervised} & -- \\
Contrastive & \seqsplit{ResNet50-SwAV-BS4096-2x224+6x96\_selfsupervised} & -- \\
Non-contrastive & \seqsplit{ResNet50-ClusterFit-16K-RotNet\_selfsupervised} & -- \\
Non-contrastive & \seqsplit{ResNet50-JigSaw-Goyal19\_selfsupervised} & -- \\
Non-contrastive & \seqsplit{ResNet50-JigSaw-P100\_selfsupervised} & -- \\
Non-contrastive & \seqsplit{ResNet50-RotNet\_selfsupervised} & -- \\
\addlinespace
\multicolumn{3}{l}{\textit{Training data}} \\
ImageNet-1K & \seqsplit{timm\_\_caformer\_b36\_sail\_in1k} & 01 \\
ImageNet-21K/22K & \seqsplit{timm\_\_caformer\_b36\_sail\_in22k} & 01 \\
ImageNet-1K & \seqsplit{timm\_\_caformer\_m36\_sail\_in1k} & 02 \\
ImageNet-21K/22K & \seqsplit{timm\_\_caformer\_m36\_sail\_in22k} & 02 \\
ImageNet-1K & \seqsplit{timm\_\_caformer\_s18\_sail\_in1k} & 03 \\
ImageNet-21K/22K & \seqsplit{timm\_\_caformer\_s18\_sail\_in22k} & 03 \\
ImageNet-1K & \seqsplit{timm\_\_caformer\_s36\_sail\_in1k} & 04 \\
ImageNet-21K/22K & \seqsplit{timm\_\_caformer\_s36\_sail\_in22k} & 04 \\
ImageNet-1K & \seqsplit{timm\_\_convformer\_b36\_sail\_in1k} & 05 \\
ImageNet-21K/22K & \seqsplit{timm\_\_convformer\_b36\_sail\_in22k} & 05 \\
ImageNet-1K & \seqsplit{timm\_\_convformer\_m36\_sail\_in1k} & 06 \\
ImageNet-21K/22K & \seqsplit{timm\_\_convformer\_m36\_sail\_in22k} & 06 \\
ImageNet-1K & \seqsplit{timm\_\_convformer\_s18\_sail\_in1k} & 07 \\
ImageNet-21K/22K & \seqsplit{timm\_\_convformer\_s18\_sail\_in22k} & 07 \\
ImageNet-1K & \seqsplit{timm\_\_convformer\_s36\_sail\_in1k} & 08 \\
ImageNet-21K/22K & \seqsplit{timm\_\_convformer\_s36\_sail\_in22k} & 08 \\
ImageNet-1K & \seqsplit{timm\_\_convnext\_base\_fb\_in1k} & 09 \\
ImageNet-21K/22K & \seqsplit{convnext\_base\_in22k\_classification} & 09 \\
ImageNet-1K & \seqsplit{timm\_\_convnext\_large\_fb\_in1k} & 10 \\
ImageNet-21K/22K & \seqsplit{convnext\_large\_in22k\_classification} & 10 \\
ImageNet-1K & \seqsplit{timm\_\_convnext\_small\_fb\_in1k} & 11 \\
ImageNet-21K/22K & \seqsplit{timm\_\_convnext\_small\_fb\_in22k} & 11 \\
ImageNet-1K & \seqsplit{timm\_\_convnext\_tiny\_fb\_in1k} & 12 \\
ImageNet-21K/22K & \seqsplit{timm\_\_convnext\_tiny\_fb\_in22k} & 12 \\
ImageNet-1K & \seqsplit{timm\_\_flexivit\_base\_300ep\_in1k} & 13 \\
ImageNet-21K/22K & \seqsplit{timm\_\_flexivit\_base\_300ep\_in21k} & 13 \\
ImageNet-1K & \seqsplit{timm\_\_swin\_base\_patch4\_window12\_384\_ms\_in1k} & 14 \\
ImageNet-21K/22K & \seqsplit{timm\_\_swin\_base\_patch4\_window12\_384\_ms\_in22k} & 14 \\
ImageNet-1K & \seqsplit{timm\_\_swin\_base\_patch4\_window7\_224\_ms\_in1k} & 15 \\
ImageNet-21K/22K & \seqsplit{swin\_base\_patch4\_window7\_224\_in22k\_classification} & 15 \\
ImageNet-1K & \seqsplit{timm\_\_swin\_small\_patch4\_window7\_224\_ms\_in1k} & 16 \\
ImageNet-21K/22K & \seqsplit{timm\_\_swin\_small\_patch4\_window7\_224\_ms\_in22k} & 16 \\
ImageNet-1K & \seqsplit{swin\_tiny\_patch4\_window7\_224\_classification} & 17 \\
ImageNet-21K/22K & \seqsplit{timm\_\_swin\_tiny\_patch4\_window7\_224\_ms\_in22k} & 17 \\
ImageNet-1K & \seqsplit{timm\_\_tresnet\_m\_miil\_in1k} & 18 \\
ImageNet-21K/22K & \seqsplit{timm\_\_tresnet\_m\_miil\_in21k} & 18 \\
ImageNet-1K & \seqsplit{timm\_\_vit\_base\_patch16\_224\_augreg\_in1k} & 19 \\
ImageNet-21K/22K & \seqsplit{vit\_base\_patch16\_224\_in21k\_classification} & 19 \\
ImageNet-1K & \seqsplit{timm\_\_vit\_base\_patch32\_224\_augreg\_in1k} & 20 \\
ImageNet-21K/22K & \seqsplit{vit\_base\_patch32\_224\_in21k\_classification} & 20 \\
ImageNet-1K & \seqsplit{timm\_\_vit\_small\_patch16\_224\_augreg\_in1k} & 21 \\
ImageNet-21K/22K & \seqsplit{vit\_small\_patch16\_224\_in21k\_classification} & 21 \\
\addlinespace
\end{longtable}
\endgroup

\clearpage
\subsection{Supplementary methods}\label{sec:implementation_details}

\subsubsection{Model-recovery simulations}\label{sec:recovery_implementation}
For the correlation-margin analysis, independent zero-mean Gaussian noise with standard deviation $k\sigma_i$ was added to each entry of the source-model RDM, where $\sigma_i^2=\widehat{\operatorname{Var}}(\mathbf{d}_i)(0.46^{-2}-1)$, so that noisy and noise-free RDMs correlate at approximately 0.46 at the reference noise level $k=1$. For model recovery with independently fitted candidates, the ridge penalty was chosen separately for each response target from six values between 0.001 and 100 by Pearson correlation on the 200 validation images, and readouts were refitted for each source model, noise level, and noise sample. Response noise was calibrated separately for each source model and noise level on a seeded 100-image subset of the fitting images, by bracketing and bisection of the noise standard deviation, so that the Spearman correlation between noise-free and noisy cosine-distance RDMs reached $[1+k^2(0.46^{-2}-1)]^{-1/2}$, which equals 0.46 at $k=1$.

\subsubsection{fMRI preprocessing}\label{sec:preprocessing_implementation}
Only echo 2 (TE = 28.82\,ms) was processed and analyzed. To avoid repeated interpolation, all spatial corrections were estimated as transforms on the native acquisition grid and composed, so that each volume was resampled only once. Slice timing was corrected with Kendrick Kay's pyslicetime implementation (\texttt{tseries\allowbreak interp.m}), which in the same step upsampled the data from the acquired TR of 1.9\,s to the 1.0\,s grid used by GLMsingle. Gradient-nonlinearity distortion was estimated with FSL's \texttt{gradient\_unwarp.py} from one SBRef per session \citep{jenkinson2012fsl}. Susceptibility-induced distortion was corrected with FSL FUGUE, using fieldmaps ($\Delta\mathrm{TE}=1.02$\,ms) that were co-registered within each session and interpolated along the session timeline to give one fieldmap per run. MCFLIRT then estimated rigid-body head motion relative to the distortion-corrected SBRef. Runs were registered within and across sessions with FLIRT, and the functional reference was registered with ANTs to the participant's T2w image in T1w space \citep{avants2011ants}. All transforms were composed into a single warp and applied to the slice-time-corrected echo-2 volumes in one spline-interpolated pass, giving 1.778\,mm isotropic voxels.

\subsubsection{Image properties and PPCA likelihoods}\label{sec:ood_implementation}
We quantified 13 low-level image properties: luminance mean, RMS contrast (the standard deviation of normalized grayscale intensities) \citep{peli1990contrast,bex2002spatial}, Hasler--Suesstrunk colorfulness \citep{hasler2003colourfulness}, CIELAB chroma, saturation-weighted hue entropy, the spatial-frequency slope of the radially averaged power spectrum \citep{field1987relations,vanderschaaf1996modelling}, the log ratio of power in the upper to the lower half of the radial frequency range \citep{torralba2003statistics}, mean Sobel edge magnitude, the log ratio of horizontal to vertical gradient energy \citep{coppola1998distribution,hansen2004horizontal}, the horizontal center of mass of edge energy, left--right symmetry, grayscale entropy, and the JPEG compression ratio \citep{forsythe2011predicting,machado2015computerized}.

For the prediction-space reference, predicted responses within the high-level visual ROI were obtained by applying the encoding weights, expressed in raw-feature coordinates, and the intercept to the raw feature vectors. For each PPCA model, the retained dimensionality was the smallest number of components explaining 95\% of training variance, with at least 20 components in prediction space. The likelihood used the empirical variance along retained axes and one isotropic residual variance, estimated as the mean of the remaining fitted eigenvalues with a floor of $10^{-10}$.

\subsubsection{Matched-control distribution displays}\label{sec:matching_implementation}
So that the quality of each match can be judged, each subpanel of Fig.~\ref{fig:image_controls}c shows marginal coordinate distributions for the full held-out natural pool, the selected controls, and the controversial images. Every coordinate was standardized against its participant- and split-specific held-out pool, and distributions were calculated separately for each split or, for model-dependent spaces, for each model--split combination. Each distribution was summarized by 101 quantiles at equally spaced probabilities from 0.005 to 0.995, and these were pooled with equal weight per distribution. For the model-feature space, the display used the first 10 of the 20 principal-component coordinates used for matching.

\end{document}